\documentclass[11pt,a4paper]{article}

\usepackage[margin=1in]{geometry}
\usepackage[T1]{fontenc}
\usepackage[english]{babel}
\usepackage{amsmath,amssymb,amsthm}
\usepackage{microtype}
\usepackage{xcolor}
\usepackage{tikz}
\usepackage{todonotes}
\usepackage{lineno,caption}
\usepackage[normalem]{ulem}
\usepackage[hidelinks]{hyperref}
\usepackage{todonotes}
\usetikzlibrary{positioning}

\newtheorem{theorem}{Theorem}[section]
\newtheorem{lemma}[theorem]{Lemma}
\newtheorem{corollary}[theorem]{Corollary}

\theoremstyle{definition}
\newtheorem{definition}[theorem]{Definition}

\theoremstyle{remark}
\newtheorem{remark}[theorem]{Remark}

\newif\ifshowchanges
\showchangesfalse

\DeclareRobustCommand{\added}[1]{%
  \ifshowchanges{\color{blue}#1}\else#1\fi
}
\DeclareRobustCommand{\deleted}[1]{%
  \ifshowchanges{\color{red}\sout{#1}}\fi
}
\newenvironment{addedblock}
  {\ifshowchanges\color{blue}\fi}
  {}

\makeatletter
\newcounter{algorithm}
\newcommand\ftype@algorithm{4}
\newcommand\ext@algorithm{loa}
\newcommand\fps@algorithm{tbp}
\newcommand\algorithmname{Algorithm}
\newcommand\fnum@algorithm{\algorithmname~\thealgorithm}
\newenvironment{algorithm}[1][tbp]
  {\@float{algorithm}[#1]}
  {\end@float}
\makeatother

\newcommand{\ket}[1]{\lvert#1\rangle}
\newcommand{\bra}[1]{\langle#1\rvert}
\newcommand{\Ot}{\widetilde O}

\definecolor{pseudocodekeyword}{RGB}{30,85,64}
\newcommand{\pseudokeyword}[1]{%
  \textbf{\textcolor{pseudocodekeyword}{#1}}%
}
\newsavebox{\pseudocodebox}
\newenvironment{pseudocode}[1]{%
  \par\medskip
  \setlength{\fboxsep}{5pt}%
  \begin{lrbox}{\pseudocodebox}%
  \begin{minipage}{\dimexpr\linewidth-2\fboxsep-2\fboxrule\relax}
  \if\relax\detokenize{#1}\relax
  \else
    \textbf{#1}\par
  \fi
}{%
  \end{minipage}%
  \end{lrbox}%
  \noindent
  \fcolorbox{black!18}{black!4}{\usebox{\pseudocodebox}}%
  \par\medskip
}

\hypersetup{
  pdftitle={Batched Grover Search for Problems in Computational Geometry},
  pdfauthor={Khaled Elbassioni and Saurabh Ray}
}

\title{Batched Grover Search for Problems in Computational Geometry}

\author{%
  Khaled Elbassioni\textsuperscript{1}
  \qquad
  Saurabh Ray\textsuperscript{2,3}\\[0.8em]
  \small
  \begin{tabular}{c}
    \textsuperscript{1}Khalifa University of Science and Technology,\\
    Abu Dhabi, United Arab Emirates\\[0.4em]
    \textsuperscript{2}Division of Science,
    New York University Abu Dhabi,\\
    United Arab Emirates\\[0.4em]
    \textsuperscript{3}Center for Quantum and Topological Systems,\\
    NYUAD Research Institute, United Arab Emirates
  \end{tabular}
}

\date{}

\begin{document}
\raggedbottom

\maketitle

\begin{abstract}
Many output-sensitive geometric algorithms maintain disjoint
coordinate intervals and, in every round, need a random or an
extreme input point from each interval. For $n$ input points in
arbitrary order, the points of different intervals interleave,
and separate Grover searches for $k$ intervals cost
$\Theta(k\sqrt n)$ quantum queries. We introduce
\emph{batched Grover search}, a quantum algorithm which returns
for each of $k$ intervals a uniformly random point, or a point
maximizing an objective, among the points that satisfy a
predicate associated with that interval. It uses
$O(\sqrt{nk}\log(n/\delta))$ input queries for failure
probability $\delta$ and no quantum random-access memory
beyond the input oracle. Our second contribution is a transfer
lemma, which turns every randomized classical algorithm that
accesses its input through such batches into a quantum
algorithm; for algorithms expressible through batched queries,
designing a quantum algorithm reduces to designing and
analyzing a classical one.

As applications, we compute the maxima and the convex hull of
$n$ planar points in arbitrary order with
$O(\sqrt{nh}\log^2(n/\delta))$ and
$O(\sqrt{nh}\log^4(n/\delta))$ input queries, respectively,
where $h$ is the output size. This improves on the work of
Fukuzawa, Goodrich, and Irani (SoCG 2025), whose
$\widetilde O(\sqrt{nh})$ bounds require lexicographically
sorted input, and is optimal up to polylogarithmic factors.
With the same query bound and for input in arbitrary order,
the approach also yields upper envelopes of lines,
half-plane intersections, \deleted{and }
farthest-point Voronoi diagrams\added{, and, with the query
bound for maxima, upper envelopes of horizontal unit-length
segments}.
\end{abstract}



\section{Introduction}\label{sec:intro}
Kirkpatrick and Seidel~\cite{KS85,KS86} compute planar maxima and planar convex hulls in $O(n\log h)$ time, where $h$ is the output size. Their algorithms maintain disjoint intervals of $x$-coordinates that still contain unreported output, and in every round they split each interval and locate an extreme input point in each part. Fukuzawa, Goodrich, and Irani~\cite{FGI25,FGI26} combined this scheme with Grover search~\cite{BBHT98} and obtained $\widetilde O(\sqrt{nh})$ quantum input queries for both problems on lexicographically sorted input. In this paper, we remove this sortedness assumption.

\textbf{Problems.}
Let $S=(p_1,\ldots,p_n)$ be a sequence of $n\ge2$ points in the plane, $p_i=(x_i,y_i)$, in arbitrary order. An index $j$ \emph{dominates} an index $i$ if $x_j>x_i$ and $y_j>y_i$. The \emph{maxima set} $\mathcal M(S)$ consists of the indices that no index dominates; thus all indices of a maximal point belong to it. The \emph{convex hull problem} asks for the hull vertices in clockwise order, each represented by the smallest index at which it occurs; a hull that is a segment or a point is reported by its endpoints or by that point. In both problems, $h$ is not known in advance.

\begin{figure}[!htbp]
\centering
\begin{tikzpicture}[x=.85cm,y=.46cm,font=\small]
\foreach \x/\tone in {0/blue,3/orange,6/teal}
  \fill[\tone!15] (\x,0) rectangle ++(3,2.7);
\draw[densely dashed,black!60] (3,0)--(3,2.7) (6,0)--(6,2.7);
\draw[->,black!70] (0,0)--(9.4,0) node[right] {$x$};
\foreach \x/\y/\tone in {0.7/.8/blue,1.4/1.9/blue,2.35/1.25/blue,
  3.55/1.55/orange,4.4/.65/orange,5.25/2/orange,6.65/1.45/teal,7.65/.8/teal,8.45/1.85/teal}
  \fill[\tone!65!black] (\x,\y) circle (2pt);
\node[left] at (0,-.78) {(a)};
\node[left] at (0,-1.68) {(b)};
\foreach \i/\tone in {1/blue,2/blue,3/blue,4/orange,5/orange,6/orange,7/teal,8/teal,9/teal}
  {\filldraw[fill=\tone!19,draw=white] (\i-1,-1.12) rectangle ++(1,.68);
   \node at (\i-.5,-.78) {\i};}
\foreach \i/\tone in {1/teal,2/orange,3/blue,4/teal,5/blue,6/orange,7/blue,8/orange,9/teal}
  {\filldraw[fill=\tone!19,draw=white] (\i-1,-2.02) rectangle ++(1,.68);
   \node at (\i-.5,-1.68) {\i};}
\end{tikzpicture}
\caption{Interval membership, indicated by color. (a) In sorted input, each interval occupies a contiguous range of indices. (b) In arbitrary order, the indices of different intervals interleave.}
\label{fig:layout}
\end{figure}
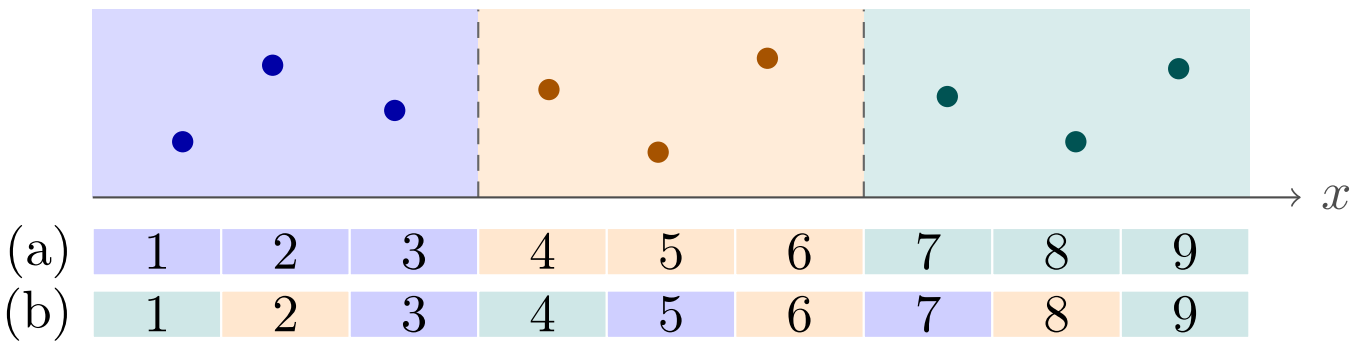

\textbf{Input in arbitrary order.}
For sorted input, the points of every interval occupy a contiguous range of indices and can be searched separately. For input in arbitrary order, the indices of different intervals interleave (Figure~\ref{fig:layout}), so a search confined to one interval ranges over all $n$ indices, and searching $k$ intervals with one point each costs $\Theta(k\sqrt n)$ quantum queries at constant error per search. Sorting the input first does not help: writing out a sorted copy takes $\Omega(n)$ queries, since it determines the parity of $n$ bits encoded in the coordinates (\deleted{Lemma~\ref{lem:materialization-lower-bound}}\added{Appendix~\ref{app:materialize}}), and comparison-based quantum sorting takes $\Omega(n\log n)$ comparisons~\cite{HNS02}.

\textbf{Batched Grover search.}
Our first contribution answers the requests of all intervals of a round together. It operates on $m$ records, in our applications the $n$ input points, each with a totally ordered \emph{key} such as its $x$-coordinate. Given $k$ disjoint open key intervals, each with a predicate, a \emph{batched sampling query} returns for every interval a uniformly random index among the records whose key lies in the interval and that satisfy its predicate, and a \emph{batched optimization query} returns such an index maximizing a given objective (Section~\ref{sec:queries}). Theorem~\ref{thm:batched-grover} answers either query with $O(\sqrt{mk}\log(m/\varepsilon))$ input queries and error at most $\varepsilon$. The algorithm runs $k$ independent Grover trials over the union of the marked records of all intervals, each capped at $O(\sqrt{m/k})$ iterations, and stores verified outcomes until every interval is answered. To evaluate its marking predicate, a trial needs the \emph{description} of the interval that contains the key of its current index, which is in superposition; the description consists of its endpoints and predicate parameters. Retrieving it separately in each trial would cost $\Theta(Ck^2)$ gates per Grover iteration of all $k$ trials together, where $C$ bounds the cost of processing one record. Instead, we sort the $k$ keys together with the $2k$ endpoints by a reversible sorting network and assign all descriptions in one scan. The search then uses $\Ot(C\sqrt{mk})$ gates, $\Ot(Ck)$ auxiliary qubits, and no quantum random-access memory (QRAM)~\cite{GLM08,JR23} beyond the input oracle.

D\"urr, Heiligman, H{\o}yer, and Mhalla~\cite{DHHM06} established $\widetilde O(\sqrt{mk})$ quantum queries for finding an optimum of each of $k$ types, where every index has one type; batched optimization is the case in which the type of an index is the interval containing its key. Relative to~\cite{DHHM06}, our contribution lies in the sampling query, with independent uniform answers conditional on success, needed because exact medians can cost linearly many queries~\cite{NW99}, and in gate and space bounds for interval descriptions that change between calls.

\textbf{Transfer lemma.}
Our second contribution simplifies the design of quantum algorithms for geometric problems. One formulates a randomized classical algorithm that accesses the input only through batched queries and direct reads of records, and analyzes it classically. If it is correct with probability at least $1-\delta/2$ after $Q_0$ direct reads and at most $L$ batched queries with $k_1,k_2,\ldots$ groups, the transfer lemma (Lemma~\ref{lem:transfer}) yields a quantum algorithm with $O(Q_0+\log(nL/\delta)\sum_\ell\sqrt{nk_\ell})$ input queries. \deleted{Neither step involves amplitude amplification or reversible circuits.} Our refinement algorithms have $O(h)$ groups per batch.

\textbf{Results.}
We count queries $Q$ to the input oracle $U_S$, gates $G$ other than these queries, classical bit operations $W$, and auxiliary qubits $S_{\rm aux}$, as defined in Section~\ref{sec:prelim}. For planar maxima, the \emph{local cost} $C\ge\log n$ bounds the bit length of a point record with its index and the cost of comparing two keys. For rational hull input, it is bounded by a polynomial $C_H(b,\lambda)$ in the bit length $b$ of numerators and denominators and in $\lambda=\lceil\log(n/\delta)\rceil$ (Appendix~\ref{sec:hull-bits}).

\begin{theorem}[Planar maxima]\label{thm:main}
Let $0<\delta<1/2$. Given $U_S$ for $n$ points in arbitrary order, a quantum algorithm outputs $\mathcal M(S)$ with probability at least $1-\delta$ and uses
\[
 Q=O(\sqrt{nh}\log^2(n/\delta)),\qquad G,W=\Ot(C\sqrt{nh}),\qquad S_{\rm aux}=\Ot(Ch).
\]
\end{theorem}

\begin{theorem}[Planar convex hull]\label{thm:hull}
Let $0<\delta<1/2$. Given $U_S$ for $n$ rational points in arbitrary order, a quantum algorithm outputs the hull vertices in clockwise order with probability at least $1-\delta$ and uses
\[
 Q=O(\sqrt{nh}\log^4(n/\delta)),\qquad G,W=\Ot(C_H\sqrt{nh}),\qquad S_{\rm aux}=\Ot(C_Hh).
\]
\end{theorem}

These results improve on Fukuzawa, Goodrich, and Irani~\cite{FGI25}, whose $\Ot(\sqrt{nh})$ bounds require lexicographically sorted input; Table~\ref{tab:results} also lists other earlier algorithms. Our bounds are optimal up to polylogarithmic factors: by reductions from counting~\cite{NW99}, both problems require $\Omega(\sqrt{nh})$ queries on some sorted inputs (Theorem~\ref{thm:lower} in Appendix~\ref{app:query-lower-bounds}).

\begin{table}[!htbp]
\centering\small
\begin{tabular}{@{}llll@{}}
\textbf{Problem} & \textbf{Input order} & \textbf{Bound} & \textbf{Cost model}\\
\hline
Both & sorted & $\Ot(\sqrt{nh})$~\cite{FGI25} & input queries\\
Maxima & arbitrary & $\Ot(h\sqrt n)$ via~\cite{DH96} & input queries\\
Hull & arbitrary & $\Ot(h\sqrt n)$~\cite{SST02,LU10} & geometric operations\\
Both & arbitrary & $\Ot(\sqrt{nh})$ (Theorems~\ref{thm:main} and~\ref{thm:hull}) & input queries
\end{tabular}
\caption{Quantum upper bounds for $n$ input points and output size $h$; $\Ot$ suppresses factors polylogarithmic in $n/\delta$ for failure probability $\delta$, and Theorems~\ref{thm:main} and~\ref{thm:hull} give our factors explicitly.}
\label{tab:results}
\end{table}
\textbf{Further applications.}
We demonstrate batched Grover search on maxima and convex hulls, but the technique applies more widely: the transfer lemma applies to every randomized algorithm that accesses its input through batched queries. Appendix~\ref{app:applications} derives $O(\sqrt{nh}\log^4(n/\delta))$-query algorithms for upper envelopes of lines with distinct slopes, intersections of half-planes given a strictly interior point, and farthest-point Voronoi diagrams of sites in general position, with $h$ the respective output size. \added{Without using hulls or maxima, it also computes upper envelopes of unit segments with $O(\sqrt{nh}\log^2(n/\delta))$ queries.}

\textbf{Related work.}
Classically, both problems take $O(n\log h)$ time~\cite{KS85,KS86,Chan96}, Afshani, Barbay, and Chan~\cite{ABC17} give instance-optimal algorithms, and several simple hull algorithms use random pivots~\cite{BS97,Wenger97,GK24}, as ours does. In the quantum setting, repeatedly finding the rightmost point above the last reported height by maximum finding~\cite{DH96} yields maxima with $\Ot(h\sqrt n)$ queries. For hulls, Sadakane, Sugawara, and Tokuyama~\cite{SST02} use $\Ot(h\sqrt n)$ geometric operations, Lanzagorta and Uhlmann~\cite{LU10} use $O(\sqrt{nh})$ under distributional assumptions that permit filtering, and Wang and Zhou~\cite{WZ21} use $\Ot(h\sqrt N)$ time on a prepared quantum representation of a domain of size $N$. For 3SUM-hard geometric problems such as point-on-three-lines, Ambainis and Larka~\cite{AL20} give quantum algorithms and Buhrman, Loff, Patro, and Speelman~\cite{BLPS22} give conditional lower bounds; Aaronson, Chia, Lin, Wang, and Zhang~\cite{ACLWZ20} study closest pair and related problems. Among gate-efficient primitives, van Apeldoorn, Gribling, and Nieuwboer~\cite{AGN24} find all elements marked by one predicate, and Wang, Xu, and Zhang~\cite{WXZ26} find small values over contiguous index ranges; neither handles scattered groups.

\textbf{Organization.}
Sections~\ref{sec:prelim}--\ref{sec:transfer} give the model, Theorem~\ref{thm:batched-grover}, and the transfer lemma, Sections~\ref{sec:maxima} and~\ref{sec:hull} treat maxima and hulls, and Section~\ref{sec:conclusion} concludes.

\section{Preliminaries}\label{sec:prelim}
We now fix the notation and the model in which all resource bounds are stated. We write $[m]=\{1,\ldots,m\}$, $[P]$ for the indicator of a proposition $P$, $\log x=\max\{1,\log_2 x\}$ for $x>0$, and $\ln$ for the natural logarithm. In each statement, $\Ot$ suppresses factors polynomial in $\log(n/\delta)$, where $n$ is the input size and $\delta$ the failure probability; in Theorem~\ref{thm:batched-grover} and Lemma~\ref{lem:transfer} these factors are polynomial in $\log(m/\varepsilon)$ and $\log(nL/\delta)$.

The input oracle acts as $U_S\ket i\ket z=\ket i\ket{z\oplus\operatorname{enc}(p_i)}$, where $\operatorname{enc}(p_i)$ is a fixed-width binary encoding of $p_i$ and $\oplus$ is bitwise exclusive-or. A classical controller builds quantum circuits from bounded-arity gates with unrestricted connectivity and may use earlier measurement outcomes to build later circuits. Each application of $U_S$ or $U_S^{-1}$ to one register counts as one query in $Q$, also if several registers are queried in the same step; these applications may be executed one after another through a single oracle. We count other elementary gates in $G$, controller bit operations in $W$, and auxiliary qubits in $S_{\rm aux}$, excluding the implementation of $U_S$. Apart from $U_S$, our algorithms use no QRAM.

\section{Batched queries}\label{sec:queries}
This section defines batched queries and shows how to answer them with Grover search: Section~\ref{sec:groups} gives the algorithm of Theorem~\ref{thm:batched-grover}, and Section~\ref{sec:marking-main} implements its marking step.

A batched query is posed on records $d_1,\ldots,d_m$ with a \emph{key} $\chi(i)$, computed from $i$ and $d_i$, in a totally ordered domain. It specifies $k$ disjoint open key intervals $I_j=(a_j,b_j)$ with $a_j<b_j$, where $1\le k=O(m)$, and for each interval a Boolean predicate $f_j$ and, for optimization, an objective $K_j$ with totally ordered values, both computed from $i\in[m]$ and $d_i$. The \emph{group} of $I_j$ is $G_j=\{i\in[m]:\chi(i)\in I_j\}$, and its \emph{eligible set} is $A_j=\{i\in G_j:f_j(i)=1\}$.

\begin{definition}[Batched queries]\label{def:batched}
A \emph{batched sampling query} returns, independently for each $j$ with $A_j\ne\varnothing$, a uniformly random index of $A_j$. A \emph{batched optimization query} returns, for each $j$ with $A_j\ne\varnothing$, the index of $A_j$ maximizing $K_j$, with ties broken toward the smallest index. Both return $\bot$ for each $j$ with $A_j=\varnothing$. A batched query is \emph{exact} if its answers have precisely these distributions, that is, if it never errs.
\end{definition}

Each interval has a classical \emph{description} that contains its endpoints and the parameters for evaluating $f_j(i)$ and $K_j(i)$ from $i$ and $d_i$; it is fixed during a query but may depend on the outputs of earlier batched queries. Loading $d_i$ and evaluating $\chi(i)$, $f_j(i)$, and $K_j(i)$ takes $O(1)$ input queries. A query may append $O(k)$ \emph{supplied records}, given classically and treated as additional indices; the hull algorithm uses them for interval endpoints. The \emph{local cost} $C\ge\log m$ bounds the bit length of records and descriptions and the gate count, workspace, and bit operations for computing and comparing keys and evaluating $f_j$ and $K_j$.

Optimization reduces to sampling~\cite{DH96}: if $r$ eligible indices improve the current answer, replacing it by a uniformly random one of them leaves $(r-1)/2$ improving indices in expectation. Our quantum algorithm applies this principle in every epoch.

\subsection{Batched Grover search}\label{sec:groups}
We now state the main result of this section and prove it. The algorithm proceeds in \emph{epochs}; each epoch runs $k$ independent Grover trials whose marking predicate is the union of the current marked sets of all groups and then updates every group from the \emph{verified} outcomes, the measured indices that satisfy the marking predicate when it is evaluated classically. Lemma~\ref{lem:capped} analyzes one trial, and Lemma~\ref{lem:progress} bounds the number of epochs.

\begin{theorem}[Batched Grover search]\label{thm:batched-grover}
Let $\varepsilon\in(0,1/2)$. Either batched query can be answered with $O(\sqrt{mk}\log(m/\varepsilon))$ input queries, $\Ot(C\sqrt{mk})$ further gates and classical bit operations, and $\Ot(Ck)$ auxiliary qubits. With probability at least $1-\varepsilon$, every group receives a correct answer, and conditional on this event the answers of a sampling query are independent and uniform in their eligible sets.
\end{theorem}

We first recall Grover search. For a predicate $F$ on $[N]$, it starts in $\ket{u_N}=N^{-1/2}\sum_{i=1}^N\ket i$, and each iteration applies $O_F\ket i=(-1)^{F(i)}\ket i$ and then the diffusion $D_N=2\ket{u_N}\bra{u_N}-I$. If $N$ is a power of two, Hadamard gates prepare $\ket{u_N}$ and $D_N$ uses $O(\log N)$ gates. If $F$ marks $R$ indices, measuring after $J$ iterations yields a marked index with probability $\sin^2((2J+1)\theta)$ for $\sin^2\theta=R/N$, uniformly among the marked indices (Lemma~\ref{lem:grover} in Appendix~\ref{app:search}).

The number of marked indices is unknown and changes between epochs, so the number of iterations cannot be tuned to it. Instead, a \emph{trial} draws its number of iterations at random below a cap that depends on a parameter $k$, the number of trials per epoch. The choice $J=0$ covers the case of many marked indices, and a uniform $J$ the case of few.

\begin{lemma}[Capped search]\label{lem:capped}
Let $F$ mark $R$ indices of $[N]$, let $1\le k\le N$, and let $T$ be the least power of two with $T\ge\sqrt{N/k}$. A \emph{trial} sets $J=0$ with probability $1/2$ and otherwise draws $J$ uniformly from $\{0,\ldots,T-1\}$, measures $(D_NO_F)^J\ket{u_N}$, and accepts the outcome $i$ if and only if $F(i)=1$. A trial uses $O(\sqrt{N/k})$ evaluations of $F$. If $R>0$, it accepts with probability at least $\frac18\min\{1,R/k\}$, and conditional on acceptance its output is uniform on the marked indices. If $R=0$, it never accepts.
\end{lemma}

Appendix~\ref{app:search} proves the lemma by a direct calculation from Lemma~\ref{lem:grover}.

\begin{figure}[!htbp]
\centering
\begin{tikzpicture}[font=\small,
 box/.style={draw,rounded corners,fill=blue!5,
              minimum height=9mm,inner xsep=3pt,align=center}]
\node[box] (assign) {Assign\\records $V$};
\node[box,right=4mm of assign] (test) {Compute\\test bits};
\node[box,fill=orange!14,right=4mm of test] (phase) {Apply $Z$ on\\active lanes};
\node[box,right=4mm of phase] (undo) {Uncompute tests,\\apply $V^{-1}$};
\node[box,right=4mm of undo] (diffuse) {Diffuse on\\active lanes};
\node[box,above=7mm of phase] (steps) {Synchronized steps $s=1,\ldots,T-1$};
\node[box,left=4mm of steps] (prepare) {Prepare lanes};
\node[box,right=4mm of steps] (measure) {Measure, verify,\\and update};
\draw[->] (prepare)--(steps);
\draw[->] (steps)--(measure);
\draw[densely dotted,black!65] (steps.south)--(phase.north);
\draw[->] (assign)--(test);
\draw[->] (test)--(phase);
\draw[->] (phase)--(undo);
\draw[->] (undo)--(diffuse);
\end{tikzpicture}
\caption{An epoch (top) and one synchronized step (bottom). The circuit $V$ loads the \deleted{candidate data}\added{record $d_{i_t}$} and the interval record into every lane\added{ $t$}; in step $s$, lane $t$ is active if $s\le J_t$.}
\label{fig:epoch-schedule}\label{fig:marking-flow}
\end{figure}
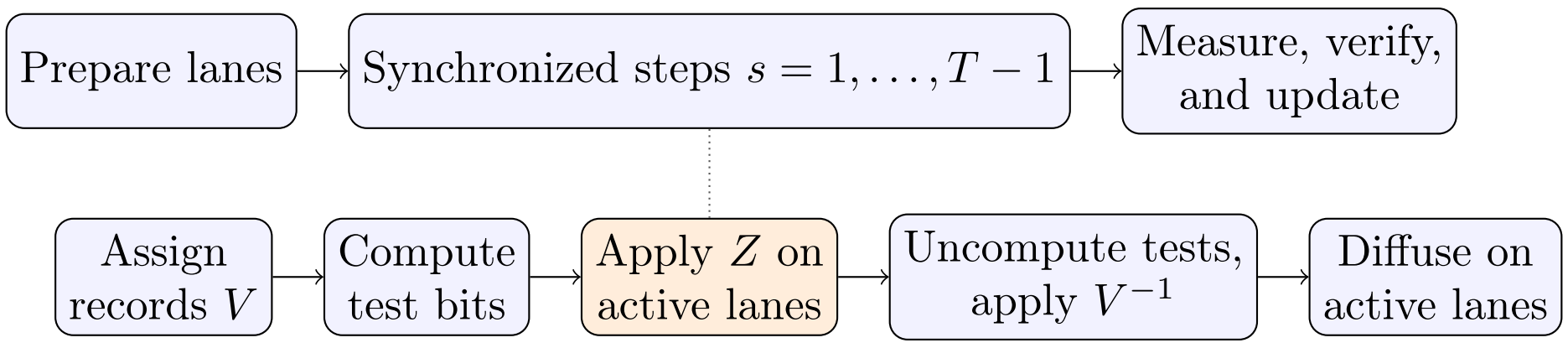

\textbf{Epochs.}
An epoch runs $k$ independent trials with a common predicate in parallel on index registers called \emph{lanes}. We pad the $m+O(k)$ indices, including supplied records, to a power of two $N=O(m)$ with $N\ge k$; padded indices are never marked. In synchronized step $s=1,\ldots,T-1$, lane $t$ is \emph{active} if $s\le J_t$, where $J_t$ is its iteration count, and only active lanes receive $O_F$ and $D_N$. All lanes are measured and verified (each measured index is checked by evaluating $F$ with one query) before any answer is updated (Algorithm~\ref{alg:batched} and Figure~\ref{fig:epoch-schedule}). An epoch thus uses $O(\sqrt{mk})$ input queries.

Each group $j$ keeps a \emph{stored answer} $\mathrm{ans}_j$, initially $\bot$, and its marked set $M_j\subseteq A_j$ depends on $\mathrm{ans}_j$. For sampling, $M_j=A_j$ until group $j$ has an answer and $M_j=\varnothing$ afterwards, and the update stores the first verified outcome of group $j$ in lane order. For optimization, $M_j$ consists of the eligible indices that improve the stored answer, so that $M_j=A_j$ initially, and the update stores the best among the stored answer and the verified outcomes of group $j$.

\begin{algorithm}[!htb]
\caption{Batched Grover search for one batched query with error $\varepsilon$}\label{alg:batched}
\begin{pseudocode}{}
\begin{tabbing}
\qquad\=\qquad\=\qquad\=\kill
$\mathrm{ans}_j\gets\bot$ for all $j\in[k]$;\quad $T\gets$ the least power of two with $T\ge\sqrt{N/k}$\\
\pseudokeyword{repeat} $\eta=\lceil\gamma^{-1}\ln(N/\varepsilon)\rceil$ times\added{, with the constant $\gamma$ of Lemma~\ref{lem:progress}}:\\
\>Let $F$ be the indicator function of $\bigcup_j M_j$ for the current sets $M_j$.\\
\>\pseudokeyword{for each} lane $t$: $J_t\gets0$ w.p.\ $1/2$, else $J_t\gets$ uniform in $\{0,\ldots,T-1\}$\\
\>Prepare every lane in the state $\ket{u_N}$.\\
\>\pseudokeyword{for} $s=1,\ldots,T-1$:\\
\>\>Apply $O_F$ (Section~\ref{sec:marking-main}) and then $D_N$ to every lane $t$ with $s\le J_t$.\\
\>Measure all lanes, obtaining $i_1,\ldots,i_k$, and discard every $i_t$ with $F(i_t)=0$.\\
\>\pseudokeyword{for each} group $j$:\\
\>\>\emph{Sampling:} if $\mathrm{ans}_j=\bot$, set $\mathrm{ans}_j$ to the first remaining $i_t\in G_j$.\\
\>\>\emph{Optimization:} set $\mathrm{ans}_j$ to the best of $\mathrm{ans}_j$ and the remaining $i_t\in G_j$.\\
\pseudokeyword{return} $(\mathrm{ans}_1,\ldots,\mathrm{ans}_k)$
\end{tabbing}
\end{pseudocode}
\end{algorithm}

The next lemma shows that an epoch reduces the total number of marked indices by a constant factor in expectation. It applies to any update that halves the marked set of a group whenever a trial \emph{hits} a suitable subset, that is, accepts one of its elements.

\begin{lemma}[Progress in one epoch]\label{lem:progress}
At the start of an epoch, let $\rho_j=|M_j|$ and call $\rho=\sum_j\rho_j$ the \emph{residual}. For each $j$ with $\rho_j>0$, let $S_j\subseteq M_j$ have size at least $\lceil\rho_j/2\rceil$, and suppose that the update never increases $\rho_j$ and reduces it to at most $\rho_j/2$ whenever a trial accepts an element of $S_j$. Conditional on the state at the start of the epoch, the residual $\rho'$ after the update satisfies
\[
 \mathbb E[\rho']\le(1-\gamma)\rho,
 \qquad\text{where }\gamma=\tfrac14\bigl(1-e^{-1/32}\bigr).
\]
Hence, if the initial residual is at most $N$, it is nonzero after $\eta=\lceil\gamma^{-1}\ln(N/\varepsilon)\rceil$ epochs with probability at most $\varepsilon$.
\end{lemma}

The proof (Appendix~\ref{app:search}) shows that if $\rho\le k$, every group with $\rho_j>0$ is hit with constant probability, and otherwise so are the groups with $\rho_j\ge\rho/(2k)$, which hold half of the residual.

Both update rules satisfy the hypothesis of Lemma~\ref{lem:progress}. For sampling, let $S_j=M_j$, since one verified outcome empties $M_j$. For optimization, let $S_j$ consist of the $\lceil\rho_j/2\rceil$ best indices of $M_j$; an accepted element of $S_j$ becomes the new answer, and fewer than $\lceil\rho_j/2\rceil$ indices improve on it. Appendix~\ref{app:search} combines these lemmas into a proof of Theorem~\ref{thm:batched-grover}.

\subsection{Reversible assignment of interval records}\label{sec:marking-main}
It remains to implement a synchronized step, that is, the phase oracle on all active lanes. On a basis state $\ket{i_1,\ldots,i_k}$, lane $t$ can load $d_{i_t}$ and compute $\chi(i_t)$, but its marking predicate also requires the description of the interval containing $\chi(i_t)$. We first assign these descriptions classically, then make the assignment reversible, and finally add the local tests.

The \emph{interval record} $\mathrm{rec}_j$ consists of the description of $I_j$ and the state of group $j$: for sampling, a flag indicating whether it is still unanswered, and for optimization, the objective value of its stored answer. The all-zero record $\mathrm{rec}_\bot$ is assigned to keys outside all intervals and to padded indices, and $\mathrm{rec}(i)$ denotes the record assigned to $i$. Given $i$, $d_i$, and $\mathrm{rec}(i)$, the predicate $F(i)$ evaluates the condition of the group and is zero for $\mathrm{rec}_\bot$.

\textbf{Classical assignment.}
We form a \emph{query entry} for each lane, with key $\chi(i_t)$ and a blank destination field, and two \emph{boundary entries} for each interval: a \emph{start entry} with key $a_j$ carrying $\mathrm{rec}_j$ and an \emph{end entry} with key $b_j$ carrying $\mathrm{rec}_\bot$. We sort the entries by key, ordering equal keys as $\text{end}<\text{query}<\text{start}$, and scan them from left to right with a running record, initially $\mathrm{rec}_\bot$. A boundary entry replaces the running record by its own record, and a query entry copies it into its destination. By Lemma~\ref{lem:assign} (Appendix~\ref{app:routing-schedule}), the scan is correct.

\begin{lemma}[Assignment]\label{lem:assign}
After the scan, the destination of the query entry of lane $t$ is $\mathrm{rec}_j$ if $\chi(i_t)\in I_j$, and $\mathrm{rec}_\bot$ if $\chi(i_t)$ lies in no interval.
\end{lemma}

\textbf{Reversible circuit.}
We pad the entries with dummy entries that sort last to a power-of-two length $B=O(k)$ and sort them with a bitonic network~\cite{Batcher68}, which fixes the positions and directions of all $(B/4)\log_2B(\log_2B+1)$ comparators in advance (Appendix~\ref{app:routing-schedule}). Following~\cite{Beals13}, a comparator computes the decision bit $\zeta=[\kappa(U)>\kappa(V)]$ of its entries $U,V$ into a fresh qubit, where $\kappa$ consists of the key and the entry type, and exchanges the complete entries controlled on $\zeta$. Its inverse undoes the exchange and then recomputes the comparison on the restored entries to reset $\zeta$ (Figure~\ref{fig:reversible-comparison-exchange} in Appendix~\ref{app:routing-circuit}).

Since the classical scan overwrites its running record, the circuit computes the running record after each position $r$ into a fresh register $\Gamma_r$ and XORs it into the destinations of query entries, with $O(C)$ gates per position. Uncomputing $\Gamma_B,\ldots,\Gamma_1$ keeps the destinations, and the inverse network returns every query entry with its destination to its lane; destinations never enter a comparison, so the inverse comparators still reset all decision qubits.

\textbf{Marking and cleanup.}
Let $V$ be the circuit that loads $d_{i_t}$ into every lane and performs the assignment, leaving all other temporary registers zero. A step applies $V$, computes $F(i_t)$ into a fresh test qubit of every lane, applies a Pauli $Z$ to the test qubits of the active lanes, uncomputes the tests, and applies $V^{-1}$~\cite{Bennett73,Barenco95}. With $u_t=1$ for active lanes and $u_t=0$ otherwise, and with a work register that holds all temporary data of the step, this maps
\begin{equation}\label{eq:phase}
 \ket{i_1,\ldots,i_k}\ket{0}_{\rm work}
 \longmapsto (-1)^{\sum_{t=1}^k u_t F(i_t)}
 \ket{i_1,\ldots,i_k}\ket{0}_{\rm work},
\end{equation}
which is $O_F$ on every active lane, on basis states and hence by linearity on superpositions. The diffusion of the active lanes completes the step (Figure~\ref{fig:marking-flow}).

\textbf{Costs and supplied records.}
Sorting $O(k)$ entries of $O(C)$ qubits takes $O(k\log^2(k+1))$ comparators, and the scan takes $O(k)$ record operations. Hence a step uses $O(k)$ input queries, $O(Ck\log^2(k+1))$ gates, and $O(Ck+k\log^2(k+1))$ auxiliary qubits for the entries, the scan registers, and the decision bits; a separate scan over all descriptions in every lane would use $\Theta(Ck^2)$ gates. Supplied records are loaded in the same way: we sort them by index together with the query entries, a supplied record preceding queries with the same index, and the scan copies a supplied record into a query entry exactly when their indices agree\added{ (Appendix~\ref{app:supplied})}. This costs one further sort of $O(k)$ entries. Appendix~\ref{sec:routing} gives all register-level details, and its Figure~\ref{fig:routing-trace} traces a complete marking step.

\section{Transfer from randomized classical algorithms}\label{sec:transfer}
Our geometric algorithms issue many adaptive batched queries, interleaved with classical computation and direct reads. A quantum algorithm can simulate them by answering each batched query with Theorem~\ref{thm:batched-grover} and splitting the failure probability among the queries.

\begin{lemma}[Transfer lemma]\label{lem:transfer}
Let $0<\delta<1/2$, and let $\mathsf A$ be a randomized classical algorithm that accesses $n$ records only through exact batched queries (Definition~\ref{def:batched}) and direct reads, that is, queries to individual records, and whose computation between consecutive batched queries terminates for every possible sequence of earlier outputs. Suppose that, with probability at least $1-\delta/2$, $\mathsf A$ is correct after at most $Q_0$ direct reads, at most $W_0$ other bit operations, and $\nu\le L$ batched queries, where the $\ell$-th batched query has $k_\ell\le k_{\max}$ groups and $\sum_{\ell=1}^{\nu}\sqrt{nk_\ell}\le\Phi$. If the bound $L\ge1$ is known in advance and $C$ is the local cost (Section~\ref{sec:queries}) of the queries of $\mathsf A$, a quantum algorithm returns a correct output with probability at least $1-\delta$ and uses
\[
\begin{aligned}
Q&=O(Q_0+\Phi\log(nL/\delta)),&
G&=O(CQ_0)+\Ot(C\Phi),\\
W&=O(W_0+CQ_0)+\Ot(C\Phi),&
S_{\rm aux}&=\Ot(Ck_{\max}).
\end{aligned}
\]
\end{lemma}

\begin{proof}
The quantum algorithm called the {\em simulation} runs the controller of $\mathsf A$, answers every batched query by Theorem~\ref{thm:batched-grover} with error $\varepsilon=\delta/(2L)$, and reports failure if $\mathsf A$ requests more than $L$ batched queries. A call of the subroutine \emph{fails} if the success event of Theorem~\ref{thm:batched-grover} does not occur. Given the history, a call fails with probability at most $\varepsilon$, and if it does not fail, its answer has the distribution $\mu$ of the exact answer. We may therefore imagine that the answer of each call is generated by first drawing an exact answer $a\sim\mu$ and returning $a$ unless the call fails.

Alongside the simulation, we consider an execution of $\mathsf A$ that uses the same random bits and receives the exact answers $a$. The two executions coincide until the first failed call, and a failure occurs among the first $L$ calls with probability at most $L\varepsilon=\delta/2$. By hypothesis, the execution of $\mathsf A$ is incorrect or violates a bound on $\nu$, the group counts, $Q_0$, or $W_0$ with probability at most $\delta/2$. Hence the simulation is correct and within these bounds with probability at least $1-\delta$. On this event, summing Theorem~\ref{thm:batched-grover} over the queries, each on $O(n)$ indices, gives $O(\Phi\log(nL/\delta))$ input queries and $\Ot(C\Phi)$ gates and bit operations; direct reads add $Q_0$ queries and $O(CQ_0)$ operations, the remaining computation adds $W_0$, and register reuse bounds $S_{\rm aux}$.
\end{proof}

\section{Planar maxima}\label{sec:maxima}
We now apply the transfer lemma to planar maxima: Section~\ref{sec:maxima-alg} gives a randomized refinement algorithm based on batched queries, and Section~\ref{sec:maxima-transfer} derives Theorem~\ref{thm:main}. To remove ties, we use the lexicographically ordered keys
\[
 X_i=(x_i,-y_i,i)\qquad\text{and}\qquad Y_i=(y_i,-x_i,-i).
\]
If two points have equal $x$-coordinates, the second key components order their keys $X$ and $Y$ in opposite directions; the same holds for equal $y$-coordinates, and for coincident points the indices do so. Hence $j$ dominates $i$ if and only if $X_j>X_i$ and $Y_j>Y_i$ (Appendix~\ref{app:max-ties}). We call $Y_i$ the \emph{height} of $i$, and $j$ lies \emph{to the right} of $i$ if $X_j>X_i$. Thus $i$ is maximal if and only if its height exceeds that of every index to its right.

\subsection{Randomized classical algorithm}\label{sec:maxima-alg}
The algorithm maintains disjoint \emph{active} key intervals, each containing an unreported maximal index, together with thresholds that summarize the heights to their right. In each round it splits every active interval at a random pivot, reports the pivot if it is maximal, and keeps the halves that still contain a maximal index.

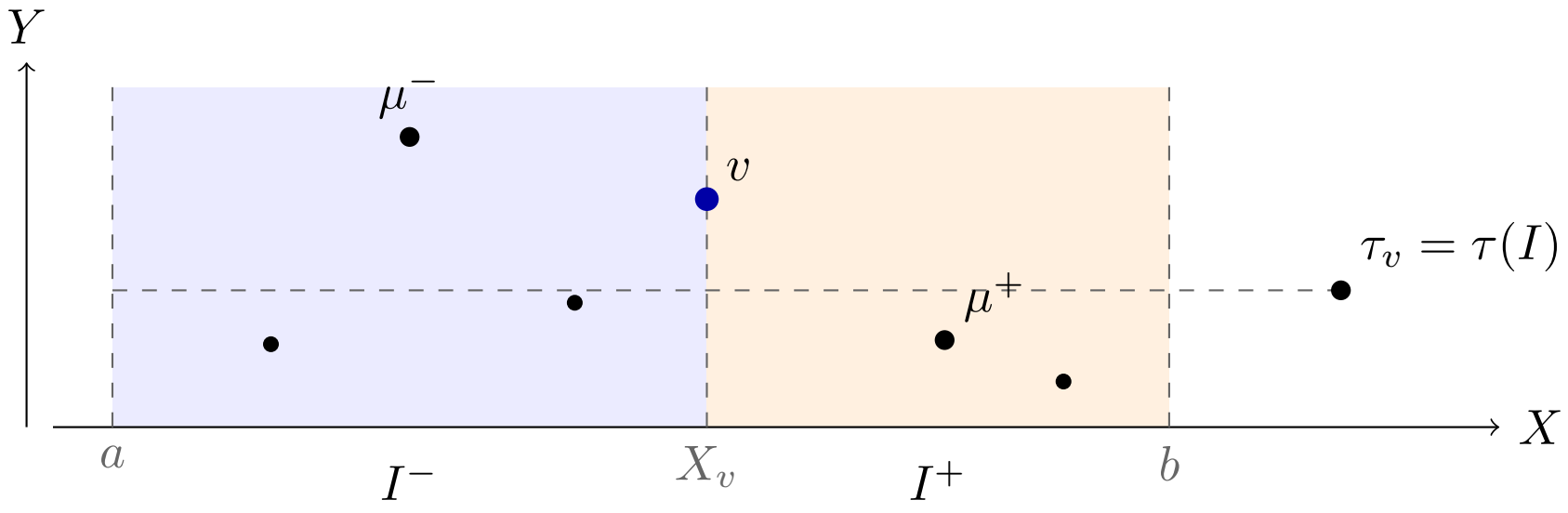
\begin{figure}[!htb]
\centering
\begin{tikzpicture}[x=.94cm,y=.59cm,font=\small]
\fill[blue!8] (0,0) rectangle (4.5,4.1);
\fill[orange!12] (4.5,0) rectangle (8,4.1);
\draw[->] (-.45,0)--(10.5,0) node[right] {$X$};
\draw[->] (-.65,0)--(-.65,4.4) node[above] {$Y$};
\draw[dashed,black!60] (0,0) node[below] {$a$} -- (0,4.1);
\draw[dashed,black!60] (4.5,0) node[below] {$X_v$} -- (4.5,4.1);
\draw[dashed,black!60] (8,0) node[below] {$b$} -- (8,4.1);
\draw[dashed,black!60] (0,1.65)--(9.3,1.65);
\fill (9.3,1.65) circle (2pt) node[above right] {$\tau_v=\tau(I)$};
\fill (2.25,3.5) circle (2pt) node[above] {$\mu^-$};
\fill[blue!65!black] (4.5,2.75) circle (2.4pt) node[above right,text=black] {$v$};
\fill (6.3,1.05) circle (2pt) node[above right] {$\mu^+$};
\fill (1.2,1.0) circle (1.6pt);
\fill (3.5,1.5) circle (1.6pt);
\fill (7.2,.55) circle (1.6pt);
\node[font=\small] at (2.25,-.64) {$I^-$};
\node[font=\small] at (6.25,-.64) {$I^+$};
\end{tikzpicture}
\caption{One refinement step. The pivot $v$ is reported since $Y_v>\tau_v$, the left child is kept since $\mu^->Y_v$, and the right child is discarded since $\mu^+<\tau(I)$.}
\label{fig:maxima-refinement}
\end{figure}

Formally, an \emph{active pair} $(I,\tau)$ consists of an open key interval $I=(a,b)$ and the threshold $\tau=\tau(I)=\max\{Y_i:X_i\ge b\}$. Maxima over empty sets are $-\infty$, $Y_\bot=-\infty$, and initially the only pair is the entire key range with threshold $-\infty$. Each round of Algorithm~\ref{alg:maxima} issues two batched queries with key $X_i$ and the always-true predicate. A batched sampling query selects a uniform pivot $v_I$ in each active interval $I=(a,b)$, which splits it into $I^-=(a,X_{v_I})$ and $I^+=(X_{v_I},b)$, and a batched optimization query finds the maximum heights $\mu^-,\mu^+$ of all children. Only indices to the right of the pivot can dominate it, so it is maximal if and only if $Y_{v_I}>\tau_v=\max\{\mu^+,\tau\}$. The right child inherits $\tau$, the left child receives $\max\{Y_{v_I},\tau_v\}$, and a child is kept if its maximum height exceeds its threshold (Figure~\ref{fig:maxima-refinement}).

\begin{algorithm}[!htb]
\caption{Randomized planar maxima}\label{alg:maxima}
\begin{pseudocode}{}
\begin{tabbing}
\qquad\=\qquad\=\kill
$\mathcal H\gets\varnothing,\quad \mathcal A\gets\{((-\infty,+\infty),-\infty)\}$\\
\pseudokeyword{while} $\mathcal A\ne\varnothing$:\\
\>$(v_I)_I\gets$ \textbf{Batched Sampling} on all active intervals\\
\>$(u^-_I,u^+_I)_I\gets$ \textbf{Batched Optimization} of $Y_i$ on $I^-=(a,X_{v_I})$ and $I^+=(X_{v_I},b)$\\
\>\>for every active interval $I=(a,b)$\\
\>$\mathcal N\gets\varnothing$\\
\>\pseudokeyword{for each} $(I,\tau)\in\mathcal A$:\\
\>\>$(\mu^-,\mu^+)\gets(Y_{u^-_I},Y_{u^+_I}),\quad \tau_v\gets\max\{\mu^+,\tau\}$\\
\>\>\pseudokeyword{if} $Y_{v_I}>\tau_v$: add $v_I$ to $\mathcal H$\\
\>\>\pseudokeyword{if} $\mu^->\max\{Y_{v_I},\tau_v\}$: add $(I^-,\max\{Y_{v_I},\tau_v\})$ to $\mathcal N$\\
\>\>\pseudokeyword{if} $\mu^+>\tau$: add $(I^+,\tau)$ to $\mathcal N$\\
\>$\mathcal A\gets\mathcal N$\\
\pseudokeyword{return} $\mathcal H$
\end{tabbing}
\end{pseudocode}
\end{algorithm}

The following invariant, proved by induction over the rounds in Appendix~\ref{app:maxima-invariant}, implies that the algorithm reports exactly the maximal indices and that every query has $O(h)$ groups.

\begin{lemma}[Maxima invariant]\label{lem:invariant}
After every round of Algorithm~\ref{alg:maxima}, every index in the output set $\mathcal H$ is maximal, every maximal index outside $\mathcal H$ lies in an active interval, every active interval contains such an index, and every active pair satisfies $\tau=\tau(I)$; hence $|\mathcal A|\le h-|\mathcal H|$.
\end{lemma}

To bound the number of rounds, note that uniform pivots shrink the interval of a fixed index by a constant factor in expectation. In general, a \emph{refinement} maintains disjoint groups of \emph{candidates}, here the indices in active intervals, and repeatedly splits every group at a pivot; Section~\ref{sec:hull}\added{ and Appendix~\ref{app:unit-envelope}} reuse\deleted{s} the following statement.

\begin{lemma}[Refinement depth]\label{lem:depth}
Consider a refinement of $n$ candidates in which, in every round, each active group of size $g$ chooses a pivot of uniformly random rank $r\in[g]$ in a fixed order and is replaced by at most two groups, of at most $r-1$ candidates below and $g-r$ above the pivot. Then some group is active after $D$ rounds with probability at most $n^2(3/4)^D$.
\end{lemma}

The proof is a direct calculation and is given in Appendix~\ref{app:maxima-invariant}.

\subsection{Applying the transfer lemma}\label{sec:maxima-transfer}
We now verify the hypotheses of Lemma~\ref{lem:transfer} for Algorithm~\ref{alg:maxima}. Each child of a pivot of rank $r$ among $g$ indices has at most $r-1$ or $g-r$ indices, so by Lemma~\ref{lem:depth} no interval is active after $D=\lceil\ln(2n^2/\delta)/\ln(4/3)\rceil$ rounds, except with probability $\delta/2$. By Lemma~\ref{lem:invariant}, a round has $k\le h$ active intervals, and its two batched queries have $k$ and $2k$ groups. Reading the answers and updating the intervals takes $O(k)$ direct reads and $O(Ck)$ bit operations. Active intervals are nonempty, so the simulation reports failure if it receives $\bot$ for one. We take $L=2D$, $k_{\max}=2h$, $\Phi=O(D\sqrt{nh})$, $Q_0=O(Dh)$, and $W_0=O(CDh)$, and since $h\le n$ and $D=O(\log(n/\delta))$, Lemma~\ref{lem:transfer} yields Theorem~\ref{thm:main}.

\section{Planar convex hulls}\label{sec:hull}
The hull algorithm follows the same pattern, but splitting an interval now requires the hull edge that crosses the splitting line. After a random rotation, Section~\ref{sec:hull-alg} gives a classical algorithm on explicit lists, Section~\ref{sec:hull-batched} expresses it through batched queries, and Section~\ref{sec:hull-transfer} bounds its resources. We describe the upper hull; the lower hull is symmetric.

\textbf{Random rotation.}
We draw an integer $\omega$ uniformly from $\{0,\ldots,M_{\rm rot}-1\}$, where $M_{\rm rot}$ is the least power of two with $M_{\rm rot}\ge8n^2/\delta$, and use, in place of the keys of Section~\ref{sec:maxima}, the coordinates $(X_i,Y_i)=(x_i-\omega y_i,\,\omega x_i+y_i)$. This rotation followed by a scaling has determinant $1+\omega^2>0$ and preserves hull vertices and their cyclic order. Two distinct points share their coordinate $X$ for at most one $\omega$, so some pair does so with probability at most $\binom n2/M_{\rm rot}\le\delta/16$. We henceforth assume that this does not happen (see Appendix~\ref{app:hull-ties}).

\subsection{Randomized classical algorithm}\label{sec:hull-alg}
We follow the random-cut recursion of Kirkpatrick and Seidel~\cite[Theorem~4.1]{KS86}. \emph{Candidates} are the points under consideration in the current interval. A \emph{cut} is a vertical line $X=c$ that contains no candidate, and the \emph{bridge} of a cut with respect to a candidate set $P$ is the edge of the upper hull of $P$ that crosses it. We describe both parts in turn.

\textbf{Recursion.}
An \emph{active interval} $I=(X_a,X_b)$ is bounded by known upper hull vertices $a,b$ and contains an input point in its interior. The algorithm first finds the leftmost and rightmost points $a_0,b_0$. If they coincide, the hull is a point; if no point lies strictly between them, the upper hull is the segment $a_0b_0$; otherwise $(X_{a_0},X_{b_0})$ is active. To refine $I$, the algorithm chooses a uniform interior index $v$ and places the cut $c$ halfway between $X_v$ and the next larger coordinate $X_z$ among the interior points and $b$. Let $P$ consist of the interior points and $a,b$. Since $a$ and $b$ are hull vertices, the upper hull of $P$ is the part of the upper hull of $S$ between them, so the bridge $(u,w)$ of $P$ is a hull edge. The algorithm reports $u,w$ and keeps those of the children $(X_a,X_u)$ and $(X_w,X_b)$ that contain input points (Figure~\ref{fig:hull-refinement}; pseudocode in Appendix~\ref{app:classical-hull-time}). The construction on $(X_i,-Y_i)$ yields the lower hull; the upper chain from left to right and then the lower chain from right to left give the clockwise order.

\begin{figure}[tbp]
\centering
\begin{tikzpicture}[x=.93cm,y=.62cm,font=\small]
\fill[blue!8] (0,0) rectangle (3,4.15);
\fill[blue!8] (7,0) rectangle (10,4.15);
\draw[->] (-.35,0)--(10.55,0) node[right] {$X$};
\draw[->] (-.56,0)--(-.56,4.25) node[above] {$Y$};
\draw[densely dotted,black!58] (4,0) node[below] {$X_v$}--(4,1.65) (6,0) node[below] {$X_z$}--(6,1.25);
\draw[dashed,black!68] (5,0) node[below] {$c$}--(5,4.16);
\draw[black!70] (0,.50)--(1.7,2.72)--(3,3.48);
\draw[black!70] (7,3.1)--(8.5,2.42)--(10,.64);
\draw[very thick,blue!75!black] (3,3.48)--(7,3.1);
\node[above right] at (5.18,3.34) {bridge};
\fill (0,.50) circle (2pt) node[above left] {$a$};
\fill (1.7,2.72) circle (1.65pt);
\fill (3,3.48) circle (2.2pt) node[above left] {$u$};
\fill (4,1.65) circle (1.8pt) node[above left] {$v$};
\fill (6,1.25) circle (1.8pt) node[above right] {$z$};
\fill (7,3.1) circle (2.2pt) node[above right] {$w$};
\fill (8.5,2.42) circle (1.65pt);
\fill (10,.64) circle (2pt) node[above right] {$b$};
\fill (2.1,.9) circle (1.6pt);
\fill (8.7,1.1) circle (1.6pt);
\node at (1.5,-.83) {left child};
\node at (8.5,-.83) {right child};
\end{tikzpicture}
\caption{Refinement of an active interval. The cut $c$ lies halfway between $X_v$ and the next larger coordinate $X_z$, the bridge joins $u$ and $w$, and the shaded children contain the rest of the upper chain.}
\label{fig:hull-refinement}
\end{figure}
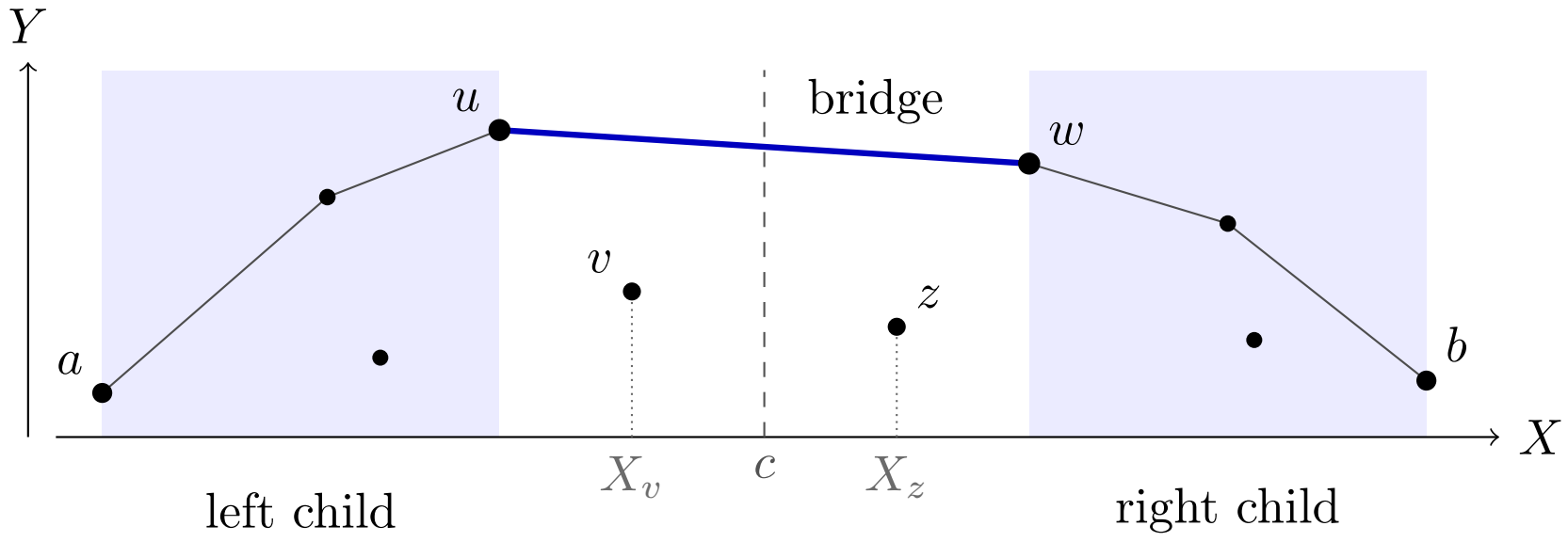

\textbf{Computing a bridge.}
Kirkpatrick and Seidel pair the \emph{surviving} candidates, those not yet discarded by their pruning, and select the median slope of the pairs~\cite[Section~4]{KS86}. Rebuilding the pairs requires visiting all survivors, and an exact median of unsorted values can require linearly many quantum queries~\cite{NW99}, so neither step can be expressed through batched queries. We instead adapt the randomized linear programming of Sadakane, Sugawara, and Tokuyama~\cite{SST02}, which Fukuzawa, Goodrich, and Irani~\cite{FGI25} apply between sorted blocks. Our procedure fixes an \emph{anchor} $o$ and tests only slopes $\sigma(o,p)=(Y_p-Y_o)/(X_p-X_o)$. Each such slope depends only on one candidate $p$, so conditions on $p$ can be evaluated at its index.

The procedure relies on a characterization of the bridge slope. For a slope $s$ and a candidate $p$, let $H_s(p)=Y_p-sX_p$. The line of slope $s$ supporting a subset $P'$ of $P$ from above has height $F_{P'}(s)=sc+\max_{p\in P'}H_s(p)$ at the cut, and $u_s,w_s$ denote the leftmost and rightmost maximizers of $H_s$ over $P'$. The next lemma, proved in Appendix~\ref{app:bridge-support}, shows that the bridge slope minimizes this height, that discarding candidates of the current interval off the bridge line preserves the minimizer, and that one support computation at a slope $s$ reveals on which side of $s$ the bridge slope lies.

\begin{lemma}[Support decisions]\label{lem:hull-support}
Let $P$ be a finite set of candidates off the cut, containing two points $a,b$ with $X_a<c<X_b$, and let $P'\subseteq P$ contain every candidate of $P$ on the line through the bridge of $P$. Then $F_{P'}$ has a unique minimizer $s^*$, the slope of the bridge. For every slope $s$, exactly one of the following holds: $X_{u_s}>c$ and $s<s^*$; $X_{w_s}<c$ and $s>s^*$; or $X_{u_s}<c<X_{w_s}$, $s=s^*$, and $u_s,w_s$ are the bridge endpoints.
\end{lemma}

\begin{figure}[tbp]
\centering
\begin{tikzpicture}[x=1.0cm,y=1.0cm,font=\small]
\foreach \shift/\lo/\hi/\anchorlabelshift in {0/-.56/.65/3pt,6.35/-.20/.25/0pt}{
  \begin{scope}[shift={(\shift,0)}]
    \def\ww{2.5}
    \fill[blue!15] (0,0)--(\ww,{\ww*\lo})--(\ww,{\ww*\hi})--cycle;
    \fill[blue!15] (0,0)--(-\ww,{-\ww*\lo})--(-\ww,{-\ww*\hi})--cycle;
    \ifdim\shift pt>0pt
      \fill[orange!22] (0,0)--(-\ww,{-\ww*\hi})--(-\ww,-1.65)--(\ww,-1.65)--(\ww,{\ww*\lo})--cycle;
      \draw[densely dotted] (-\ww,0)--(\ww,0) node[right] {$s_0$};
    \fi
    \draw[black!70,dashed] (-\ww,{-\ww*\lo})--(\ww,{\ww*\lo}) node[right] {$\alpha$};
    \draw[black!70,dashed] (-\ww,{-\ww*\hi})--(\ww,{\ww*\hi}) node[right] {$\beta$};
    \foreach \x/\y in {-1.75/1.4,1.7/1.25,-1.5/-1.23,1.38/-1.16,-1.6/.32,1.6/.40}
      \fill (\x,\y) circle (2.1pt);
    \fill (0,0) circle (2.2pt) node[above left,yshift=\anchorlabelshift] {$o$};
  \end{scope}}
\node at (0,-1.97) {(a) Two eligible points};
\node at (6.35,-1.97) {(b) No eligible points};
\end{tikzpicture}
\caption{The lines through the anchor $o$ with slopes $\alpha$ and $\beta$ bound a double wedge that contains the eligible candidates. (a) Two candidates are eligible. (b) None is eligible; the line of slope $s_0$ through $o$ separates the kept candidates from the discarded ones in the lower cone.}
\label{fig:anchor-wedge}
\end{figure}
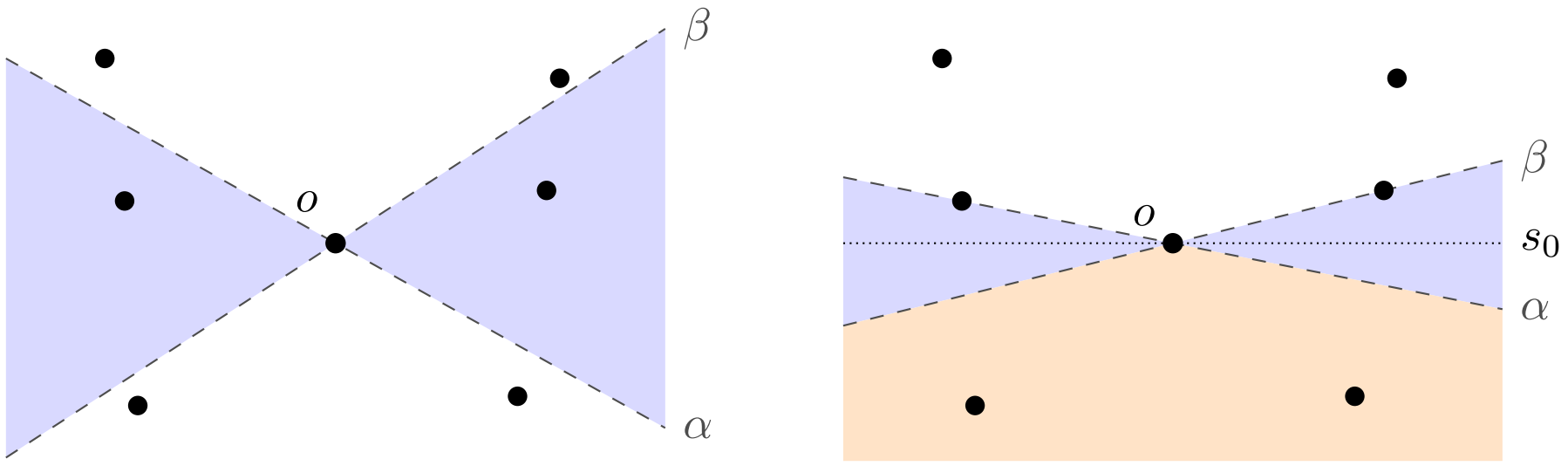

\textbf{Pruning rounds.}
Algorithm~\ref{alg:bridge-classical} computes the bridge in rounds. A round draws an anchor $o$ uniformly from the current candidate set $P'$, initially $P$, and maintains an open bracket $(\alpha,\beta)\ni s^*$, initially $(-\infty,+\infty)$. The \emph{eligible set} $E$ consists of the $p\in P'$ with $X_p\ne X_o$ and $\alpha<\sigma(o,p)<\beta$ (Figure~\ref{fig:anchor-wedge}(a)). While $E\ne\varnothing$, the round samples $p$ from $E$ and computes $u_s,w_s$ for $s=\sigma(o,p)$. By Lemma~\ref{lem:hull-support}, these are the bridge endpoints, or the bracket shrinks to $(\alpha,s)$ if $X_{w_s}<c$ and to $(s,\beta)$ if $X_{u_s}>c$; then $s^*$ stays in the bracket and $p$ leaves $E$.

If $E$ becomes empty first, the round prunes $P'$ with a rational slope $s_0\in(\alpha,\beta)$. The anchor lies strictly below the bridge line, for otherwise the slope from $o$ to a bridge endpoint across the cut would be $s^*\in(\alpha,\beta)$, making that endpoint eligible. For every candidate $p$ at a point other than $o$, the difference $H_s(p)-H_s(o)$ vanishes only at $s=\sigma(o,p)\notin(\alpha,\beta)$, so it has the same sign at $s_0$ as at $s^*$, and every candidate on the bridge line satisfies $H_{s_0}(p)>H_{s_0}(o)$. The round keeps the candidates that exceed $o$ in the order $(H_{s_0}(p),\mathrm{label}(p))$, where $\mathrm{label}(p)$ is a number assigned to each candidate, distinct for coincident copies, that breaks ties (Appendix~\ref{app:hull-ties}); the others lie in the lower cone of Figure~\ref{fig:anchor-wedge}(b). Thus each failed slope test removes a candidate from $E$, each pruning round removes the anchor, and by Lemma~\ref{lem:hull-support} the bridge is preserved. Pruning is local to one bridge computation.

\begin{algorithm}[!htb]
\caption{Randomized upper bridge on an explicit list}\label{alg:bridge-classical}
\begin{pseudocode}{\(\mathsf{Bridge}(P,c)\)}
\begin{tabbing}
\qquad\=\kill
$P'\gets P$\\
\pseudokeyword{repeat}\\
\>Sample $o$ uniformly from $P'$, and set $\mathcal R\gets\mathsf{BridgeRound}(P',c,o)$.\\
\>\pseudokeyword{if} $\mathcal R$ is a bridge: \pseudokeyword{return} $\mathcal R$, \pseudokeyword{else}: $P'\gets\mathcal R$
\end{tabbing}
\end{pseudocode}

\begin{pseudocode}{\(\mathsf{BridgeRound}(P',c,o)\)}
\begin{tabbing}
\qquad\=\kill
$(\alpha,\beta)\gets(-\infty,+\infty)$\\
\pseudokeyword{repeat}\\
\>$E\gets\{p\in P':X_p\ne X_o,\ \alpha<\sigma(o,p)<\beta\}$\\
\>\pseudokeyword{if} $E=\varnothing$: \pseudokeyword{break}\\
\>Sample $p$ uniformly from $E$, and set $s\gets\sigma(o,p)$.\\
\>Find the leftmost and rightmost maximizers $u_s,w_s$ of $H_s$ over $P'$.\\
\>\pseudokeyword{if} $X_{u_s}<c<X_{w_s}$: \pseudokeyword{return} the bridge $(u_s,w_s)$\\
\>\pseudokeyword{if} $X_{w_s}<c$: $\beta\gets s$, \pseudokeyword{else}: $\alpha\gets s$\\
\pseudokeyword{return} all $p\in P'$ with $(H_{s_0}(p),\mathrm{label}(p))>(H_{s_0}(o),\mathrm{label}(o))$ for a rational $s_0\in(\alpha,\beta)$
\end{tabbing}
\end{pseudocode}
\end{algorithm}

\subsection{Batched queries for the upper hull}\label{sec:hull-batched}
We now execute the recursion and Algorithm~\ref{alg:bridge-classical} for all active intervals of a \added{\emph{level} (one round of the recursion)} \deleted{level} together, replacing lists by groups and predicates. The \emph{bridge group} of $I=(X_a,X_b)$ consists of its interior input indices, with keys $(X_i,0)$, and two supplied copies of $a$ and $b$ with keys $(X_a,1)$ and $(X_b,-1)$. Both copies lie strictly inside the key interval $((X_a,0),(X_b,0))$, and the groups of distinct intervals are disjoint. The candidate set $P'$ is described by the pruning inequalities of earlier rounds, one per round and thus $O(\lambda)$ in total (Appendix~\ref{app:bridge-caps}), and $E$ by $P'$, the anchor, and the bracket. Each level first selects the pivots $v_I$ by a batched sampling query over the interior indices and the next larger coordinates $X_{z_I}$ by a batched optimization query over the bridge groups, which may return the copy of $b$; every round of the bridge computations then uses a batched sampling query over $P'$ in all unfinished groups to select the anchors and, per slope test, a batched sampling query over $E$ in all groups whose eligible set is not yet empty, followed, in the groups that return a sample, by two batched optimization queries over $P'$ that maximize $H_s$ with secondary keys $-X$ and $X$ and thus return $u_s$ and $w_s$.
A group with empty $E$ appends its pruning inequality at the end of the round, and a group whose bridge is known receives the false predicate for the rest of the level. Algorithm~\ref{alg:hull} combines these computations with the refinement.

\begin{algorithm}[!htb]
\caption{Randomized upper hull with batched queries}\label{alg:hull}
\begin{pseudocode}{}
\begin{tabbing}
\qquad\=\qquad\=\kill
Find the extreme indices $i_{\min},i_{\max}$ by two optimization queries.\\
\pseudokeyword{if} $X_{i_{\min}}=X_{i_{\max}}$: \pseudokeyword{return} $[i_{\min}]$\\
$\mathcal V\gets\{i_{\min},i_{\max}\}$;\quad $\mathcal A\gets\{(i_{\min},i_{\max})\}$ if a sampling query finds an interior index, else $\varnothing$\\
\pseudokeyword{while} $\mathcal A\ne\varnothing$:\\
\>$(v_I)_I\gets$ \textbf{Batched Sampling} in the interiors of the active intervals\\
\>$(z_I)_I\gets$ \textbf{Batched Optimization} of $-X_i$ subject to $X_i>X_{v_I}$\\
\>$(u_I,w_I)_I\gets$ batched bridge computations for the cuts $c_I=(X_{v_I}+X_{z_I})/2$\\
\>Add all $u_I,w_I$ to $\mathcal V$, and form the child intervals of positive width.\\
\>Use \textbf{Batched Sampling} to retain in $\mathcal A$ only the children with an input point.\\
\pseudokeyword{return} $\mathcal V$ in increasing order of $X$
\end{tabbing}
\end{pseudocode}
\end{algorithm}

\subsection{Applying the transfer lemma}\label{sec:hull-transfer}
We finally bound the groups per query, the levels, and the queries per level, and apply Lemma~\ref{lem:transfer}. Distinct active intervals span disjoint sets of hull edges, so \deleted{a query has at most $h-1$ groups per chain}\added{a level has at most $h-1$ active intervals per chain}. Since $X_u\le X_v<X_w$, the children satisfy Lemma~\ref{lem:depth}, which gives $O(\lambda)$ levels per chain with high probability.

The sampled slopes and anchors of a bridge computation have uniformly random ranks, so a slope test shrinks the eligible set by a factor $3/4$ and a pruning round halves the candidate set, both in expectation (Appendix~\ref{app:bridge-caps}). Markov's inequality and a union bound give caps of $O(\lambda)$ rounds and $O(\lambda)$ tests per round per level. A test uses at most three batched queries, so a level uses $O(\lambda^2)$ queries for its bridges, and the rotation and the caps fail with probability at most $\delta/2$ (Appendix~\ref{app:hull-budgets}).

We thus apply Lemma~\ref{lem:transfer} with the known cap $L=O(\lambda^3)$, $k_{\max}=O(h)$, and $\Phi=O(\sqrt{nh}\lambda^3)$. The direct reads cost $Q_0=O(h\lambda^3)$, and the updates for all batched queries and the output sorting cost $W_0=O(C_Hh\lambda^3)$ with exact arithmetic (\added{Appendices~\ref{sec:hull-routing} and~}\deleted{Appendix~}\ref{sec:hull-bits}). The simulation reports failure on an invalid interval or on $\bot$ for a set known to be nonempty, that is, in a pivot, anchor, or support query. These parameters yield Theorem~\ref{thm:hull}.

\section{Conclusion and open problems}\label{sec:conclusion}
Batched Grover search and the transfer lemma turn randomized refinements of disjoint intervals into quantum algorithms whose query complexity is governed by the number of groups per batch. For maxima\added{,} \deleted{and }convex hulls\added{, and envelopes of unit segments} \deleted{of input }in arbitrary order, the resulting bounds are optimal up to polylogarithmic factors. Three problems remain open. Can bounded-error quantum search~\cite{HMW03}, variable-time amplitude amplification~\cite{Amb12}, or asynchronous refinement of the intervals reduce the logarithmic factors, which arise from the nested bridge computations and the error budget, while preserving the sampling guarantee under adaptive calls? Can the same bounds be achieved with $o(h)$ quantum registers of coordinate size? Finally, three-dimensional maxima take $O(n\log h)$ time classically~\cite{KS85}; a quantum analogue requires a test for domination by points outside a group, since the points beyond an interval form a two-dimensional staircase rather than a single threshold.

\nolinenumbers
\section*{AI Statement}
ChatGPT assisted with the analysis of the synchronized search and its residual argument, the treatment of coincident points in the maxima algorithm, and manuscript drafting, restructuring, and literature checks, including the transfer-lemma exposition.
\appendix
\nolinenumbers
\captionsetup{textformat=simple}
\section{Proofs for batched Grover search}\label{app:search}
This appendix proves Lemmas~\ref{lem:capped} and~\ref{lem:progress} and Theorem~\ref{thm:batched-grover}. We use the following standard bound on Grover search.

\begin{lemma}[Grover search~\cite{BBHT98}]\label{lem:grover}
Suppose that $F$ marks $R$ indices of $[N]$, and let $\theta\in[0,\pi/2]$ satisfy $\sin^2\theta=R/N$. For every integer $J\ge0$, measuring $(D_NO_F)^J\ket{u_N}$ yields a marked index with probability $\sin^2((2J+1)\theta)$, and conditional on this event the index is uniform among the marked indices.
\end{lemma}

We begin with the capped search.

\begin{proof}[Proof of Lemma~\ref{lem:capped}]
Let $q=R/N$. If $q\ge1/2$, the branch $J=0$ alone accepts with probability at least $q/2\ge1/4$. Otherwise $0<\theta<\pi/4$, and conditional on the uniform branch the acceptance probability is
\[
 g_T(\theta)=\frac1T\sum_{J=0}^{T-1}\sin^2((2J+1)\theta)
 =\frac12-\frac{\sin(4T\theta)}{4T\sin(2\theta)}.
\]
If $T\sin(2\theta)\ge1$, then $g_T(\theta)\ge1/4$. Otherwise $\sin(2\theta)\ge4\theta/\pi$ gives $T\theta<\pi/4$, so every angle $(2J+1)\theta$ is less than $\pi/2$, and $\sin x\ge2x/\pi$ yields $g_T(\theta)\ge4T^2q/\pi^2$, as verified below. Since the uniform branch has probability $1/2$ and $T^2q\ge R/k$, the trial accepts with probability at least $\frac18\min\{1,R/k\}$. For each fixed $J$ the accepted index is uniform by Lemma~\ref{lem:grover}, hence so is that of the mixture. If $R=0$, every outcome is rejected, and $T\le2\sqrt{N/k}$ bounds the cost.
\end{proof}

We now verify the closed form of $g_T(\theta)$ and its lower bound in the small-angle case. For $0<\theta<\pi/4$, we use $\sin^2x=(1-\cos(2x))/2$ and the identity
\[
 2\sin(2\theta)\cos((4J+2)\theta)
 =\sin((4J+4)\theta)-\sin(4J\theta).
\]
Summing over $J=0,\ldots,T-1$ yields a telescoping sum and hence the expression for $g_T(\theta)$. In the small-angle case, every angle $(2J+1)\theta$ is less than $\pi/2$, so $\sin((2J+1)\theta)\ge2(2J+1)\theta/\pi$, and therefore
\[
 g_T(\theta)
 \ge\frac{4\theta^2}{\pi^2T}\sum_{J=0}^{T-1}(2J+1)^2
 =\frac{4\theta^2(4T^2-1)}{3\pi^2}
 \ge\frac{4T^2q}{\pi^2}.
\]
The last step uses $4T^2-1\ge3T^2$, which holds since $T\ge1$, and $\theta^2\ge\sin^2\theta=q$.

Finally, we prove that every epoch reduces the residual by a constant factor in expectation.

\begin{proof}[Proof of Lemma~\ref{lem:progress}]
Let $\rho>0$. By Lemma~\ref{lem:capped}, a trial accepts an element of $S_j$ with probability at least
\[
 \tfrac18\min\{1,\rho/k\}\,|S_j|/\rho\ \ge\ \rho_j/(16\max\{\rho,k\}).
\]
The trials are independent, so some trial accepts an element of $S_j$ with probability at least $1-\exp(-k\rho_j/(16\max\{\rho,k\}))$, and this reduces the residual by at least $\rho_j/2$. If $\rho\le k$, this probability is at least $1-e^{-1/16}$ for every group with $\rho_j>0$. If $\rho>k$, the groups with $\rho_j\ge\rho/(2k)$ hold at least half of the residual, and each has probability at least $1-e^{-1/32}$. In both cases the expected decrease is at least $\gamma\rho$. Iterating gives $\mathbb E[\rho_\eta]\le Ne^{-\gamma\eta}\le\varepsilon$, and $\Pr[\rho_\eta>0]\le\mathbb E[\rho_\eta]$ since the residual is a nonnegative integer.
\end{proof}

Finally, we combine Lemmas~\ref{lem:capped} and~\ref{lem:progress} with the marking step of Section~\ref{sec:marking-main}.

\begin{proof}[Proof of Theorem~\ref{thm:batched-grover}]
If the final residual is zero, every group with a nonempty eligible set has a correct stored answer, and the others return $\bot$; by Lemma~\ref{lem:progress}, the residual is nonzero with probability at most $\varepsilon$. For sampling, condition on the group of every accepted outcome and on the set of rejected trials. These events determine which lane answers each group, which groups remain marked, and whether the query succeeds; later marked sets depend only on which groups have been answered, not on the answering indices. Conditional on these events, the answers are independent and uniform in their eligible sets by Lemma~\ref{lem:capped}.

An epoch has $O(\sqrt{N/k})$ steps, and there are $\eta=O(\log(m/\varepsilon))$ epochs. By Section~\ref{sec:marking-main}, a step uses $O(k)$ input queries, $O(Ck\log^2(k+1))$ gates, and $\Ot(Ck)$ bit operations to construct its circuit; preparation and diffusion use $O(k\log N)$ gates, and verification and updates use $\Ot(Ck)$ bit operations per epoch. Multiplying by the number of steps gives the bounds on queries, gates, and bit operations, and reusing registers gives $\Ot(Ck)$ qubits.
\end{proof}

\section{Interval classification and coherent marking}\label{sec:routing}\label{app:routing}
This appendix completes the construction of Section~\ref{sec:marking-main}. Section~\ref{app:routing-schedule} specifies the entries and the comparison schedule of the classical assignment, Section~\ref{app:routing-circuit} gives its reversible implementation at the level of registers, and Section~\ref{app:supplied} shows how supplied records are loaded.

\subsection{Classical assignment and comparison schedule}\label{app:routing-schedule}
The classical assignment of Lemma~\ref{lem:assign} operates on an array of entries. Each entry consists of a key, a tag, an identifier, a source record, and a destination field of record size. The procedure has four steps.
\begin{enumerate}
\item For each lane $t$ with a valid index $i_t\le m$, it queries the data of $i_t$, keeps the data with the lane, and creates the query entry $(\chi(i_t),\mathrm{query},t,\mathrm{rec}_\bot,0)$. For each interval $I_j$ it creates the start entry $(a_j,\mathrm{start},j,\mathrm{rec}_j,0)$ and the end entry $(b_j,\mathrm{end},j,\mathrm{rec}_\bot,0)$. A lane with a padded index creates a dummy entry with key $+\infty$, tag $\mathrm{dummy}$, and zero records, and further dummy entries extend the array to a length $B=O(k)$ that is a power of two. The values $-\infty$ and $+\infty$, which occur as unbounded endpoints and as dummy keys, are represented by tags that place them below or above all finite keys, so that only finite keys require coordinate comparisons.
\item It sorts the array by key and, among equal keys, by the tag order $\mathrm{end}<\mathrm{query}<\mathrm{start}<\mathrm{dummy}$. The sort uses a fixed bitonic sorting network, exchanges complete entries, and saves the decision of every comparator in a separate bit. Identifiers and records do not enter the comparisons, so entries with equal keys and tags may appear in any order.
\item It scans the array in increasing order of position while maintaining a running record, initially $\mathrm{rec}_\bot$. At a start or end entry it replaces the running record by the source record of the entry, at a query entry it copies the running record into the destination field, and at a dummy entry it leaves the running record unchanged.
\item It undoes the saved exchanges in reverse order. Every entry then returns to its original position, so the destination field of the query entry of lane $t$ is available in lane $t$. Padded lanes receive $\mathrm{rec}_\bot$.
\end{enumerate}

The comparison schedule of the bitonic network on zero-based positions is as follows. For $w=2,4,\ldots,B$ and then for $d=w/2,w/4,\ldots,1$, the network compares the positions $r$ and $r\oplus d$ for every $r$ with $r<r\oplus d$, where $\oplus$ denotes the bitwise exclusive-or of the binary representations. The comparator sorts in ascending order if the bitwise conjunction of $r$ and $w$ is zero, and in descending order otherwise. Every stage contains $B/2$ comparators, and there are $\frac12\log_2B(\log_2B+1)$ stages. All positions and directions are independent of the data. An AKS network~\cite{AKS83} would reduce the number of comparators to $O(B\log B)$.

We now prove that the scan assigns the correct records.

\begin{proof}[Proof of Lemma~\ref{lem:assign}]
If $\chi(i_t)\in(a_j,b_j)$, the last boundary entry before the query entry is the start entry of $I_j$, since the intervals are disjoint and the end entry of $I_j$ has the larger key $b_j$. If $\chi(i_t)$ lies in no interval, the last preceding boundary entry, if any, is an end entry. By the tie order, a query at $a_j$ precedes the start of $I_j$ and a query at $b_j$ follows its end; in particular, a query at an endpoint shared by two intervals receives $\mathrm{rec}_\bot$.
\end{proof}

\subsection{Reversible implementation}\label{app:routing-circuit}
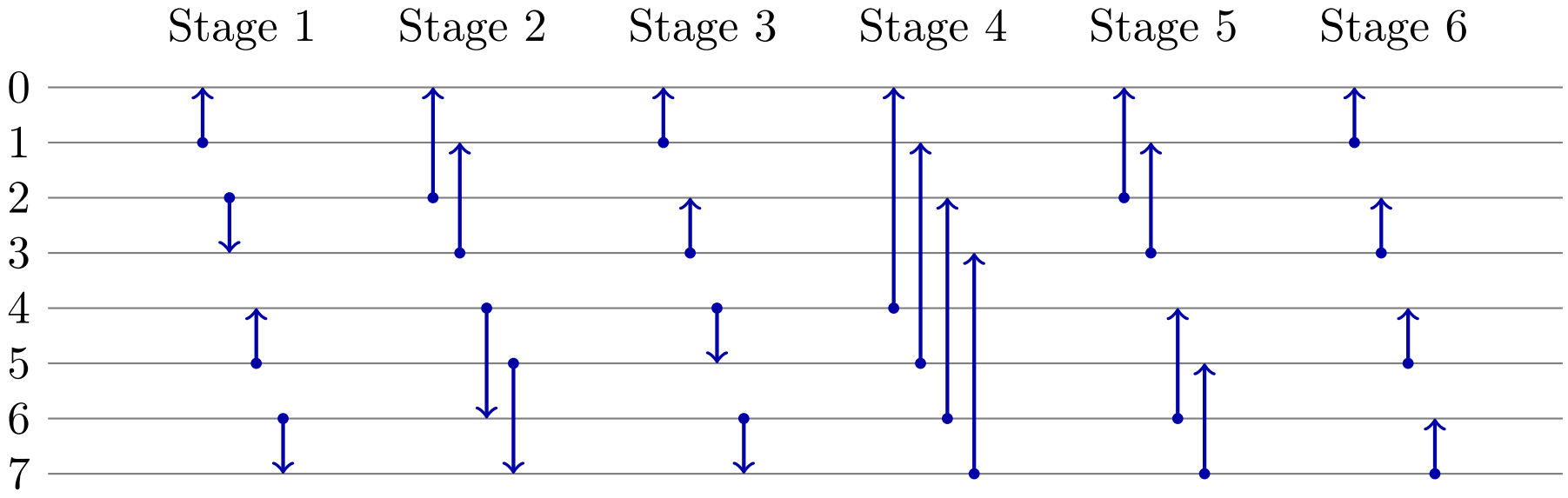
\begin{figure}[!htb]
\centering
\begin{tikzpicture}[x=1.2cm,y=.42cm,font=\small]
\foreach \r in {0,...,7}{
  \draw[black!50] (0,-\r) -- (9.6,-\r);
  \node[left] at (0,-\r) {\r};
}
\draw[blue!65!black,thick,->] (0.98,-1) -- (0.98,0);
\fill[blue!65!black] (0.98,-1) circle (1.2pt);
\draw[blue!65!black,thick,->] (1.15,-2) -- (1.15,-3);
\fill[blue!65!black] (1.15,-2) circle (1.2pt);
\draw[blue!65!black,thick,->] (1.32,-5) -- (1.32,-4);
\fill[blue!65!black] (1.32,-5) circle (1.2pt);
\draw[blue!65!black,thick,->] (1.49,-6) -- (1.49,-7);
\fill[blue!65!black] (1.49,-6) circle (1.2pt);
\node at (1.23,1.05) {Stage 1};
\draw[blue!65!black,thick,->] (2.44,-2) -- (2.44,0);
\fill[blue!65!black] (2.44,-2) circle (1.2pt);
\draw[blue!65!black,thick,->] (2.61,-3) -- (2.61,-1);
\fill[blue!65!black] (2.61,-3) circle (1.2pt);
\draw[blue!65!black,thick,->] (2.78,-4) -- (2.78,-6);
\fill[blue!65!black] (2.78,-4) circle (1.2pt);
\draw[blue!65!black,thick,->] (2.95,-5) -- (2.95,-7);
\fill[blue!65!black] (2.95,-5) circle (1.2pt);
\node at (2.69,1.05) {Stage 2};
\draw[blue!65!black,thick,->] (3.90,-1) -- (3.90,0);
\fill[blue!65!black] (3.90,-1) circle (1.2pt);
\draw[blue!65!black,thick,->] (4.07,-3) -- (4.07,-2);
\fill[blue!65!black] (4.07,-3) circle (1.2pt);
\draw[blue!65!black,thick,->] (4.24,-4) -- (4.24,-5);
\fill[blue!65!black] (4.24,-4) circle (1.2pt);
\draw[blue!65!black,thick,->] (4.41,-6) -- (4.41,-7);
\fill[blue!65!black] (4.41,-6) circle (1.2pt);
\node at (4.15,1.05) {Stage 3};
\draw[blue!65!black,thick,->] (5.36,-4) -- (5.36,0);
\fill[blue!65!black] (5.36,-4) circle (1.2pt);
\draw[blue!65!black,thick,->] (5.53,-5) -- (5.53,-1);
\fill[blue!65!black] (5.53,-5) circle (1.2pt);
\draw[blue!65!black,thick,->] (5.70,-6) -- (5.70,-2);
\fill[blue!65!black] (5.70,-6) circle (1.2pt);
\draw[blue!65!black,thick,->] (5.87,-7) -- (5.87,-3);
\fill[blue!65!black] (5.87,-7) circle (1.2pt);
\node at (5.61,1.05) {Stage 4};
\draw[blue!65!black,thick,->] (6.82,-2) -- (6.82,0);
\fill[blue!65!black] (6.82,-2) circle (1.2pt);
\draw[blue!65!black,thick,->] (6.99,-3) -- (6.99,-1);
\fill[blue!65!black] (6.99,-3) circle (1.2pt);
\draw[blue!65!black,thick,->] (7.16,-6) -- (7.16,-4);
\fill[blue!65!black] (7.16,-6) circle (1.2pt);
\draw[blue!65!black,thick,->] (7.33,-7) -- (7.33,-5);
\fill[blue!65!black] (7.33,-7) circle (1.2pt);
\node at (7.07,1.05) {Stage 5};
\draw[blue!65!black,thick,->] (8.28,-1) -- (8.28,0);
\fill[blue!65!black] (8.28,-1) circle (1.2pt);
\draw[blue!65!black,thick,->] (8.45,-3) -- (8.45,-2);
\fill[blue!65!black] (8.45,-3) circle (1.2pt);
\draw[blue!65!black,thick,->] (8.62,-5) -- (8.62,-4);
\fill[blue!65!black] (8.62,-5) circle (1.2pt);
\draw[blue!65!black,thick,->] (8.79,-7) -- (8.79,-6);
\fill[blue!65!black] (8.79,-7) circle (1.2pt);
\node at (8.53,1.05) {Stage 6};
\end{tikzpicture}
\caption{The bitonic network on eight entries; each comparator moves the smaller key to its arrowhead. All 24 comparators are fixed in advance, and each saves one decision qubit.}
\label{fig:bitonic-eight}
\end{figure}

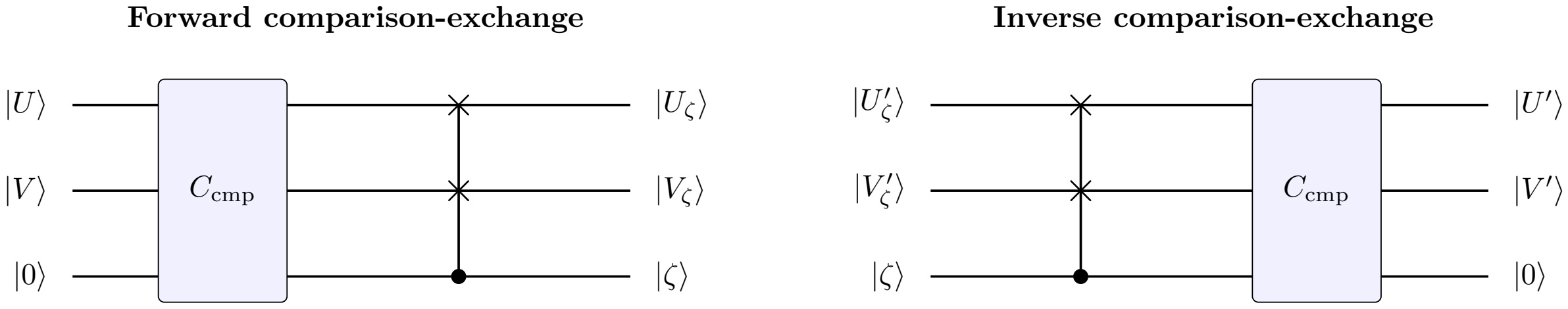
\begin{figure}[!htbp]
\centering
\resizebox{\linewidth}{!}{%
\begin{tikzpicture}[
  wire/.style={thick},
  gate/.style={draw,fill=blue!6,rounded corners=2pt},
  every node/.style={font=\small}
]

\node[font=\small\bfseries] at (3.3,1)
  {Forward comparison-exchange};

\foreach \y in {0,-1,-2}
  \draw[wire] (0,\y) -- (6.5,\y);

\node[anchor=east] at (-0.15,0)  {$\ket U$};
\node[anchor=east] at (-0.15,-1) {$\ket V$};
\node[anchor=east] at (-0.15,-2) {$\ket 0$};

\draw[gate] (1,-2.3) rectangle (2.5,0.3);
\node at (1.75,-1) {$C_{\rm cmp}$};

\draw[wire] (4.5,0) -- (4.5,-2);
\node at (4.5,0)  {\Large $\times$};
\node at (4.5,-1) {\Large $\times$};
\fill (4.5,-2) circle (2.5pt);

\node[anchor=west] at (6.65,0)  {$\ket{U_\zeta}$};
\node[anchor=west] at (6.65,-1) {$\ket{V_\zeta}$};
\node[anchor=west] at (6.65,-2) {$\ket\zeta$};

\begin{scope}[xshift=10cm]
\node[font=\small\bfseries] at (3.3,1)
  {Inverse comparison-exchange};

\foreach \y in {0,-1,-2}
  \draw[wire] (0,\y) -- (6.5,\y);

\node[anchor=east] at (-0.15,0)  {$\ket{U_\zeta'}$};
\node[anchor=east] at (-0.15,-1) {$\ket{V_\zeta'}$};
\node[anchor=east] at (-0.15,-2) {$\ket\zeta$};

\draw[wire] (1.75,0) -- (1.75,-2);
\node at (1.75,0)  {\Large $\times$};
\node at (1.75,-1) {\Large $\times$};
\fill (1.75,-2) circle (2.5pt);

\draw[gate] (3.75,-2.3) rectangle (5.25,0.3);
\node at (4.5,-1) {$C_{\rm cmp}$};

\node[anchor=west] at (6.65,0)  {$\ket{U'}$};
\node[anchor=west] at (6.65,-1) {$\ket{V'}$};
\node[anchor=west] at (6.65,-2) {$\ket 0$};
\end{scope}

\end{tikzpicture}%
}
\caption{Reversible comparison-exchange. $C_{\rm cmp}$ XORs $[\kappa(U)>\kappa(V)]$ into a decision qubit, and the controlled swap exchanges the complete entries if this bit $\zeta$ is $1$, so $(U_\zeta,V_\zeta)$ is $(U,V)$ or $(V,U)$. The inverse undoes the swap and then resets $\zeta$; primes mark destination fields that may be written in between.}
\label{fig:reversible-comparison-exchange}
\end{figure}

Figure~\ref{fig:bitonic-eight} shows the network for eight entries, Figure~\ref{fig:reversible-comparison-exchange} shows a reversible comparator, and Figure~\ref{fig:routing-trace} traces one complete marking step.

\begin{figure}[!htbp]
\centering\small
\setlength{\tabcolsep}{5pt}
\renewcommand{\arraystretch}{1.12}
\textbf{(a) Scan of the sorted entries}\par\smallskip
\begin{tabular}{@{}lcccccc@{}}
Key & $3$ & $5$ & $10$ & $10$ & $12$ & $15$\\
Entry & start $I_1$ & query 1 & end $I_1$ & start $I_2$ & query 2 & end $I_2$\\
Running record & $\mathrm{rec}_1$ & $\mathrm{rec}_1$ & $\mathrm{rec}_\bot$ & $\mathrm{rec}_2$ & $\mathrm{rec}_2$ & $\mathrm{rec}_\bot$\\
Destination & & $\mathrm{dst}_1\gets\mathrm{rec}_1$ & & & $\mathrm{dst}_2\gets\mathrm{rec}_2$ &
\end{tabular}

\par\medskip
\textbf{(b) Marking and uncomputation}\par\smallskip
\begin{tabular}{@{}lcccc@{}}
Stage & Data & Destinations & Test bits & Phase\\
\hline
After $V$ & $(d_1,d_3)$ & $(\mathrm{rec}_1,\mathrm{rec}_2)$ & $(0,0)$ & $+1$\\
Compute tests & $(d_1,d_3)$ & $(\mathrm{rec}_1,\mathrm{rec}_2)$ & $(1,0)$ & $+1$\\
Apply phases & $(d_1,d_3)$ & $(\mathrm{rec}_1,\mathrm{rec}_2)$ & $(1,0)$ & $-1$\\
Uncompute tests & $(d_1,d_3)$ & $(\mathrm{rec}_1,\mathrm{rec}_2)$ & $(0,0)$ & $-1$\\
After $V^{-1}$ & $(0,0)$ & $(0,0)$ & $(0,0)$ & $-1$
\end{tabular}
\caption{One marking step on the lanes $(1,3)$ with keys $5,12$ and the intervals $I_1=(3,10)$, $I_2=(10,15)$. (a) A query with key $10$ would lie between the two boundary entries with key $10$ and receive $\mathrm{rec}_\bot$. (b) Both lanes are active with test bits $(1,0)$; uncomputation clears all registers and leaves the phase $-1$.}
\label{fig:routing-trace}\label{fig:interval-assignment-main}
\end{figure}

We now implement the four steps reversibly. For an entry $U$, let $\kappa(U)$ consist of its key and its tag. For entries $U$ and $U'$, an ascending comparator computes the decision bit $\zeta=[\kappa(U)>\kappa(U')]$ into a qubit initialized to zero and exchanges every bit of the two entries controlled on $\zeta$; a descending comparator uses the reverse inequality. The decision qubit is kept until the inverse sort. The inverse comparator first undoes the controlled exchange and then recomputes the comparison on the restored keys, which resets $\zeta$ to zero. Destination fields may change between the two operations, because they do not enter the comparison. No decision bit is ever measured.

The scan is made reversible by computing every running record into a fresh register. Let $\Gamma_0=\mathrm{rec}_\bot$, and allocate registers $\Gamma_1,\ldots,\Gamma_B$ initialized to zero. For position $r$, let $e_r$ indicate a boundary entry, let $q_r$ indicate a query entry, and let $R_r$ be the source record of the entry. The scan computes
\[
 \Gamma_r=\begin{cases}R_r,&e_r=1,\\ \Gamma_{r-1},&e_r=0,\end{cases}
 \qquad\text{that is,}\qquad
 \Gamma_{r,v}\gets\Gamma_{r,v}\oplus(e_r\wedge R_{r,v})\oplus((1-e_r)\wedge\Gamma_{r-1,v})
\]
for every record bit $v$. Since the target is initially zero, two Toffoli gates with appropriate control polarities implement the update of each bit. For a query entry, the scan copies $\Gamma_r$ into the destination register $\mathrm{dst}_r$, which is initially zero, by $\mathrm{dst}_{r,v}\gets\mathrm{dst}_{r,v}\oplus(q_r\wedge\Gamma_{r,v})$. Reversing the computation of $\Gamma_B,\ldots,\Gamma_1$ and of the indicators clears these registers and preserves the destinations. The inverse sort then returns the filled destinations to their lanes and resets all decision qubits, and reversing the preparation of the entries leaves only the candidate data and the assigned record in each lane.

Let $\mathsf{dat}$ denote the candidate-data registers, $\mathsf{dst}$ the assigned-record registers, and $\mathsf{tmp}$ all remaining temporary registers, and let $\ket0$ denote the all-zero state of the register indicated by its subscript. For valid indices, the construction defines an assignment circuit $V$ that maps
\[
 \ket{i_1,\ldots,i_k}\ket0_{\mathsf{dat}}\ket0_{\mathsf{dst}}\ket0_{\mathsf{tmp}}
 \longmapsto
 \ket{i_1,\ldots,i_k}\ket{d_{i_1},\ldots,d_{i_k}}_{\mathsf{dat}}
 \ket{\mathrm{rec}(i_1),\ldots,\mathrm{rec}(i_k)}_{\mathsf{dst}}\ket0_{\mathsf{tmp}},
\]
where registers holding fixed classical tables are preserved and omitted. For a padded index, the circuit reversibly maps the query address to the valid index $1$, reads that point into a temporary register, and marks the entry as inactive; thus every oracle call uses a valid address, and no controlled version of the oracle is needed. All copies are XOR operations on encoded basis values, and linearity determines their action on superpositions.

After $V$, the circuit computes each test bit $F(i_t)$ into a qubit initialized to zero. Let $u_t$ be the classical flag that equals one if lane $t$ is active in the current step. The circuit applies a Pauli $Z$ gate, which fixes $\ket0$ and maps $\ket1$ to $-\ket1$, to the test qubit of lane $t$ if and only if $u_t=1$. It then uncomputes the tests and applies $V^{-1}$, which clears the assigned records, the candidate data, and all temporary registers. The inverse sort alone would not suffice for this purpose, because it does not erase the filled destinations. This establishes~\eqref{eq:phase}.

\subsection{Supplied records}\label{app:supplied}
A batched query may append $s=O(k)$ supplied records with the indices $m+1,\ldots,m+s$. We load them coherently with the circuit of Section~\ref{app:routing-circuit}, applied to the supplied records and the $k$ query entries sorted by index. A supplied record precedes the query entries with the same index, and a prefix computation provides every query entry with the most recent supplied record. If the indices agree, the record is copied into a destination field of the query entry. Reversing the scan and the sort then returns each filled destination to its lane. The sort has $O(k)$ entries, so this assignment has the same gate and space bounds as the interval assignment, and it is reversed after the loaded records have been used.

To load an original record in the same circuit, we use a valid temporary index, which equals the original index for an original record and equals $1$ for a supplied record or a padded index. We query the input oracle into a temporary register, copy its content into the candidate-data register only for an original record, and clear the temporary register with the inverse oracle. Supplied records take their data from the assignment just described. The circuit then computes the keys of all valid indices and performs the interval assignment. The number of input queries per lane and step remains constant.

\section{Proofs for planar maxima}\label{app:maxima-invariant}
This appendix proves Lemmas~\ref{lem:invariant} and~\ref{lem:depth}. Recall that an index is maximal if and only if its height exceeds the height of every index to its right.

\begin{proof}[Proof of Lemma~\ref{lem:invariant}]
We use induction over the rounds; the claims hold initially. Let $(I,\tau)$ be active with $I=(a,b)$ and pivot $v$. The indices to the right of $v$ lie in $I^+$ or have key at least $b$, so their maximum height is $\tau_v$ and the pivot test is correct. The child thresholds are correct, since $\tau(I^+)=\tau(I)$ and $\tau(I^-)=\max\{Y_v,\tau_v\}$.

For a child $J$, call an index \emph{internal} if its key lies in $J$ and \emph{external} if its key is at least the right endpoint of $J$, and let $\mu(J)$ be the maximum internal height; internal and external heights differ. If $\mu(J)<\tau(J)$, the external index of height $\tau(J)$ dominates every internal index. If $\mu(J)>\tau(J)$, the internal index of height $\mu(J)$ is higher than every index to its right and hence maximal. Thus a child is kept if and only if it contains a maximal index, which is unreported since the pivot lies in neither child. Reported indices lie in no active interval, and active intervals are disjoint.
\end{proof}

We now bound the number of rounds of a refinement.

\begin{proof}[Proof of Lemma~\ref{lem:depth}]
Let $Z_\ell(i)$ be the size of the group of candidate $i$ after round $\ell$, or zero if $i$ is in no active group. From a group of size $g$, the next group of $i$ has size at most $\max\{r-1,g-r\}$. Every value in $\{\lfloor g/2\rfloor,\ldots,g-1\}$ occurs at most twice as $\max\{r-1,g-r\}$ for $r\in[g]$, so over uniform $r$ the expected size is at most $\frac2g\sum_{j=\lfloor g/2\rfloor}^{g-1}j\le\frac{3g}4$. Hence $\mathbb E[Z_D(i)]\le n(3/4)^D$, and Markov's inequality with a union bound over the $n$ candidates proves the claim.
\end{proof}

\section{Degenerate inputs}\label{app:refinement}
This appendix justifies the treatment of ties. Section~\ref{app:max-ties} proves that the lexicographic keys of Section~\ref{sec:maxima} characterize strict dominance, and Section~\ref{app:hull-ties} analyzes the random rotation and the tie rules of the hull algorithm.

\subsection{Maxima}\label{app:max-ties}
Recall the keys $X_i=(x_i,-y_i,i)$ and $Y_i=(y_i,-x_i,-i)$. Both families are distinct across indices because of their last components. If $j$ dominates $i$, the first components yield $X_j>X_i$ and $Y_j>Y_i$. Conversely, suppose that $X_j>X_i$ and $Y_j>Y_i$. The first components yield $x_j\ge x_i$ and $y_j\ge y_i$. If exactly one of these inequalities is an equality, the second component of the corresponding key violates one of the strict key inequalities. If both are equalities, the last components order $i$ and $j$ in opposite directions in the two keys, which is again a contradiction. Hence $x_j>x_i$ and $y_j>y_i$. Negated coordinates are implemented by reversing the corresponding comparisons, so both keys can be compared directly from a record and its index. In particular, all indices of a maximal point are reported.

\subsection{Convex hulls}\label{app:hull-ties}
We first analyze the rotation of Section~\ref{sec:hull}. Recall that $\omega$ is drawn uniformly from $\{0,\ldots,M_{\rm rot}-1\}$, where $M_{\rm rot}=2^{\lceil\log(8n^2/\delta)\rceil}$, and that $(X_i,Y_i)=(x_i-\omega y_i,\,\omega x_i+y_i)$. This map is a rotation by $\arctan\omega$ followed by a uniform scaling by $\sqrt{1+\omega^2}$, so it preserves the hull vertices and their cyclic order. During a full turn, the segment between two distinct points is vertical at exactly two angles, which differ by $\pi$. The angles $\arctan\omega$ are distinct and lie in $[0,\pi/2)$, so at most one value of $\omega$ makes the segment vertical. A union bound over all pairs shows that two distinct points share their coordinate $X$ with probability at most $\binom n2/M_{\rm rot}\le\delta/16$. On the complementary event, equal coordinates $X$ identify copies of the same point.

The tie rules are as follows. Every extreme point is represented by its smallest original index. The two support optimizations maximize $H_s$ with the secondary keys $-X$ and $X$, respectively, and then prefer the smallest original index and finally the smallest candidate label; they thus select the extreme endpoints of a collinear support face. Pruning orders candidates by $(H_{s_0}(p),\mathrm{label}(p))$, so coincident copies have a fixed order at every slope. When no eligible slope remains, a coincident copy of the anchor cannot be a bridge contact, by the argument of Section~\ref{sec:hull-alg}, and therefore this tie rule preserves every bridge contact. The geometric description of the discarded region applies to all candidates at points different from the anchor.

For the depth argument, interior indices with equal coordinates $X$ are ranked by $(X_i,i)$, and the pivot is uniform in this order. Every index of the left child satisfies $X_i<X_u\le X_v$, and every index of the right child satisfies $X_i>X_w>X_v$, so the child sizes satisfy the hypothesis of Lemma~\ref{lem:depth} in the presence of duplicates as well.

\section{Bridge decisions and stopping rules}\label{app:bridges}
This appendix completes the analysis of the hull algorithm. Section~\ref{app:bridge-support} proves Lemma~\ref{lem:hull-support}. Sections~\ref{app:bridge-caps} and~\ref{app:hull-budgets} specify the pruning tests and the caps on the numbers of rounds and levels and bound the resulting failure probability. Section~\ref{sec:hull-routing} describes the records of the hull algorithm, Section~\ref{sec:hull-bits} bounds their local cost, and Section~\ref{app:classical-hull-time} analyzes the classical running time.

\subsection{Proof of the support lemma}\label{app:bridge-support}
We first introduce the affine functions whose maximum is the support height. For a candidate $\xi$, let $\ell_\xi(s)=Y_\xi+(c-X_\xi)s=sc+H_s(\xi)$, so that $F_{P'}(s)=\max_{\xi\in P'}\ell_\xi(s)$. No candidate lies on the cut, so every coefficient $c-X_\xi$ is nonzero; it is positive for candidates to the left of the cut and negative for candidates to its right. A candidate $\xi$ is a \emph{contact} of $P'$ at $s$ if $\ell_\xi(s)=F_{P'}(s)$, that is, if it lies on the line of slope $s$ that supports $P'$ from above.

\begin{proof}[Proof of Lemma~\ref{lem:hull-support}]
We first show that $F_P$ has a unique minimizer. Since $c-X_a>0$ and $c-X_b<0$, we have $\ell_a(s)\to+\infty$ as $s\to+\infty$ and $\ell_b(s)\to+\infty$ as $s\to-\infty$. The function $F_P$ is continuous, convex, and piecewise linear, so it attains its minimum. If it had two minimizers, it would be constant between them, but on some open subinterval it agrees with a single function $\ell_\xi$, whose slope is nonzero. Let $s^*$ be the unique minimizer.

Next we relate the location of the contacts to the minimizers. Let $Q\subseteq P$ be nonempty, and suppose that all contacts of $Q$ at a slope $s$ lie to the left of the cut. For every sufficiently small $h>0$, every contact $\xi$ satisfies $\ell_\xi(s-h)=F_Q(s)-h(c-X_\xi)<F_Q(s)$, and every other candidate still lies strictly below $F_Q(s)$ by continuity, so $F_Q(s-h)<F_Q(s)$. By convexity, $F_Q(t)>F_Q(s-h)$ for every $t\ge s$, so every minimizer of $F_Q$ is smaller than $s$. Symmetrically, if all contacts lie to the right of the cut, every minimizer is larger than $s$. If there are contacts $\xi_+$ to the left and $\xi_-$ to the right of the cut, then $F_Q(t)\ge\ell_{\xi_+}(t)>F_Q(s)$ for $t>s$ and $F_Q(t)\ge\ell_{\xi_-}(t)>F_Q(s)$ for $t<s$, so $s$ is the unique minimizer.

Applied to $Q=P$ at $s^*$, this shows that $P$ has contacts on both sides of the cut. The supporting line of slope $s^*$ therefore touches points of $P$ on both sides of the cut, and the segment between its leftmost and its rightmost contact is the edge of the upper hull of $P$ that crosses the cut. Hence $s^*$ is the slope of the bridge, and its endpoints are the extreme contacts.

Now let $P'$ contain every contact of $P$ at $s^*$. Then $F_{P'}(s^*)=F_P(s^*)$, and the contacts of $P'$ at $s^*$ are exactly those of $P$, because every other candidate lies strictly below the supporting line. Since these contacts lie on both sides of the cut, $s^*$ is the unique minimizer of $F_{P'}$. Finally, let $s$ be a trial slope. If $X_{u_s}>c$, all contacts of $P'$ at $s$ lie to the right of the cut, and hence $s<s^*$. If $X_{w_s}<c$, all contacts lie to the left, and hence $s>s^*$. Otherwise $X_{u_s}<c<X_{w_s}$, because no candidate lies on the cut; then $s$ is the unique minimizer, so $s=s^*$, and $u_s,w_s$ are the endpoints of the bridge. The three cases are mutually exclusive.
\end{proof}

\subsection{Pruning tests and caps}\label{app:bridge-caps}
We now specify the tests of a pruning round precisely. In a round with anchor $o$, the current bracket is $(\alpha,\beta)$, initially $(-\infty,+\infty)$, and each finite endpoint of the bracket is a previously sampled slope. For every retained candidate $\xi$ with $X_\xi\ne X_o$, the predicate computes $\sigma(o,\xi)=(Y_\xi-Y_o)/(X_\xi-X_o)$ and tests $\alpha<\sigma(o,\xi)<\beta$. Sampling from the eligible candidates therefore samples slopes with their multiplicities. If the support test at the sampled slope does not find the bridge, the slope replaces $\alpha$ or $\beta$, which excludes all candidates with this slope.

When the eligible set is empty and the bridge is still unknown, the round chooses the interior slope
\[
 s_0=\begin{cases}
 (\alpha+\beta)/2,&\alpha,\beta\text{ both finite},\\
 \alpha+1,&\alpha\text{ finite and }\beta=+\infty,\\
 \beta-1,&\alpha=-\infty\text{ and }\beta\text{ finite},\\
 0,&\alpha=-\infty\text{ and }\beta=+\infty.
 \end{cases}
\]
The pruning rule of Section~\ref{sec:hull-alg} retains the candidates above the anchor in the order at $s_0$ and keeps every candidate on the bridge line. Since the eligible set is empty, no segment from the anchor to a candidate at a different point has a slope in $(\alpha,\beta)$, so every comparison with the anchor has the same outcome at $s_0$ and at $s^*$. For coincident candidates, the label determines the comparison.

The $k$ groups of a level execute this procedure simultaneously, each with its own cut $c_j$. Within a pruning round, the anchors of all unfinished groups are sampled together. In each slope step, one batched sampling query reports the empty eligible sets and samples from the nonempty ones, and two optimization queries then return the extreme support points at the sampled slopes. A group that finds its bridge is excluded from subsequent queries. A group whose eligible set becomes empty waits until the other groups complete the current round and then appends its pruning inequality. During each call of batched Grover search, the pruning history, the anchor, the bracket, and the eligibility test are fixed; only the optimization thresholds or sampling flags change between the epochs of the call. The candidate labels and their groups remain fixed throughout a bridge computation.

We next bound the number of batched queries on one level of a chain with $k$ active intervals, for an error budget $\varepsilon_{\rm cap}$ of the classical caps. The disjoint groups contain at most $n+2k\le3n$ candidates in total. Slope tests and pruning rounds have uniformly random ranks. Ordering the $d$ eligible candidates by slope and label, a sample of rank $r$ leaves at most $\max\{r-1,d-r\}$ of them, at most $3d/4$ in expectation. Ordering the $d$ retained candidates by $(H_{s^*},\mathrm{label})$, which agrees with the order at the pruning slope $s_0$ defined above for all comparisons with the anchor, an anchor of rank $r$ leaves $d-r$ of them, at most $(d-1)/2$ in expectation; a found bridge leaves none. Hence the expected total number of retained candidates after $r$ pruning rounds is at most $3n\,2^{-r}$, and, conditional on the state at the start of a round, the expected total number of eligible candidates after $t$ slope tests is at most $3n(3/4)^t$. We use the known caps
\[
 R_*=\left\lceil\log(24n/\varepsilon_{\rm cap})\right\rceil\qquad\text{and}\qquad
 T_*=\left\lceil\frac{\ln(24nR_*/\varepsilon_{\rm cap})}{\ln(4/3)}\right\rceil .
\]
After at most $T_*$ slope tests in a round, the algorithm makes a final eligibility query. It reports failure if an eligible set is still nonempty at that point or if a bridge is still unknown after $R_*$ pruning rounds. In the execution with exact batched queries, Markov's inequality and a union bound bound the probability of these failures by $3nR_*(3/4)^{T_*}+3n\,2^{-R_*}\le\varepsilon_{\rm cap}/4$. Here the expectations refer to the process without caps, which agrees with the capped process until the first cap is exceeded, so the bound applies to the capped process as well. A level uses at most $R_*(3T_*+2)$ batched queries for its bridges, including the anchor sampling and the final eligibility query of every round, and every pruning round appends at most one inequality per group.

\subsection{Classical caps for the hull algorithm}\label{app:hull-budgets}
We now combine the caps of the bridge computations with a cap on the number of levels. The level cap of each chain is
\[
 D_H=\left\lceil\frac{\ln(16n^2/\delta)}{\ln(4/3)}\right\rceil .
\]
If the rotation is valid, Lemma~\ref{lem:depth} bounds the probability that a chain exceeds this cap by $\delta/16$, and the rotation is invalid with probability at most $\delta/16$ by Section~\ref{app:hull-ties}. We set $\varepsilon_{\rm cap}=\delta/[8(2D_H+1)]$ in the caps of Section~\ref{app:bridge-caps}, so that over at most $2D_H$ levels the conditional probability that some bridge cap is exceeded is at most $2D_H\varepsilon_{\rm cap}/4$. Altogether, the classical algorithm fails with probability less than $\delta/2$. Until it terminates or reports failure, it makes at most
\[
 L=6+2D_H\bigl(3+R_*(3T_*+2)\bigr)=O(\lambda^3)
\]
batched queries: at most six initialization queries for both chains, three refinement queries per level in addition to the bridge computations, and the bridge queries bounded above. This value of $L$ is the cap passed to Lemma~\ref{lem:transfer}. Apart from the initialization, which uses one group per query, every batched query has at most twice as many groups as there are active intervals.

If the rotation is valid and no cap is exceeded, the arguments of Section~\ref{sec:hull} establish that both chains are correct. Every original candidate on the support face of a bridge survives pruning, so the two support tie rules select the smallest original index for every newly found vertex. The endpoint copies carry the smallest original indices of their points, and since the extreme contacts are selected on both sides, points in the relative interior of a collinear edge are never reported.

\subsection{Records of the hull algorithm and endpoint copies}\label{sec:hull-routing}
We now describe how the hull algorithm instantiates the groups, the supplied records, and the interval records. Every active interval $(X_a,X_b)$ becomes the key interval $((X_a,0),(X_b,0))$ in lexicographic order. An original index $i$ has key $(X_i,0)$, and the two endpoint copies have the keys $(X_a,1)$ and $(X_b,-1)$ and carry the coordinates and representative indices of $a$ and $b$. Each copy therefore lies strictly inside its own interval, even if adjacent intervals share an endpoint. During a bridge stage, the groups and copies of a level remain fixed, and groups that have completed the stage receive the false predicate. Hence a batch always has $O(k)$ supplied records. During refinement, this assignment also supplies the right endpoint to the optimization query for the next larger coordinate.

A hull record stores the pruning history of its group together with the anchor, bracket, slope, optimization threshold, or sampling flag used by the current query. The history occupies $R_*$ slots with validity bits for unused slots. The label of a candidate is its record index, that is, its input index or the index of the supplied record of an endpoint copy. Given the record, the local circuit evaluates the stored inequalities and the current predicate or objective. Original points are transformed reversibly into the coordinates $X_i,Y_i$, whereas the endpoint copies store transformed coordinates. All local computations are reversed after the marking phase, which preserves the product of lane phases and allows Theorem~\ref{thm:batched-grover} to be applied with the local cost $C_H$ bounded in Section~\ref{sec:hull-bits}.

\subsection{Exact arithmetic and local costs}\label{sec:hull-bits}
We now bound the local cost $C_H$ in terms of the coordinate bit length $b$ and the parameter $\lambda$. Write each input coordinate as an integer numerator over a positive integer denominator, both of at most $b$ bits, and recall that $\omega$ has $O(\lambda)$ bits. For $x_i=x_i'/x_i''$ and $y_i=y_i'/y_i''$, the transformed coordinates are
\[
 X_i=\frac{x_i'y_i''-\omega y_i'x_i''}{x_i''y_i''}\qquad\text{and}\qquad
 Y_i=\frac{\omega x_i'y_i''+y_i'x_i''}{x_i''y_i''}.
\]
Before cancellation, their common denominator has at most $2b$ bits and their numerators have $O(b+\lambda)$ bits; in particular, integer inputs yield integer transformed coordinates.

Every slope $\sigma(o,p)$ is a ratio of differences of transformed coordinates, and every finite endpoint of a bracket is such a slope. A pruning slope $s_0$ is the midpoint of two such slopes, one of them plus or minus one, or zero, and every cut is the midpoint of two transformed coordinates. Thus every stored parameter is an expression of constant size in the original coordinates and in $\omega$, and its numerator and denominator have $O(b+\lambda)$ bits. In particular, no pruning slope is obtained by repeatedly bisecting an earlier one, because the bracket is reset for every anchor. Threshold keys and tests use a constant number of further rational operations on these parameters.

Exact comparisons use cross multiplication with positive denominators. Addition and multiplication of integers with $O(b+\lambda)$ bits have Boolean circuits of polynomial size, and Bennett's reversible simulation~\cite{Bennett73} yields polynomial gate and workspace costs. Divisions in slope expressions are represented by rational numerators and denominators, so no numerical approximation occurs. A local predicate checks $O(\lambda)$ pruning inequalities, by the caps of Section~\ref{app:bridge-caps}. Consequently, the record width, the evaluation of a predicate and its reversal, and the classical construction of the circuit all have cost polynomial in $b+\lambda$, and a single polynomial $C_H(b,\lambda)$ bounds these costs. For instance, with schoolbook multiplication each of the $O(\lambda)$ inequalities costs $O((b+\lambda)^2)$ gates, which gives $C_H=O(\lambda(b+\lambda)^2)$.

\subsection{Expected classical running time}\label{app:classical-hull-time}
Algorithm~\ref{alg:hull-classical} gives pseudocode for the recursion of Section~\ref{sec:hull-alg} on explicit lists.

\begin{algorithm}[!htb]
\caption{Randomized upper hull on explicit lists}\label{alg:hull-classical}
\begin{pseudocode}{}
\begin{tabbing}
\qquad\=\qquad\=\kill
Find the leftmost and rightmost representatives $a_0,b_0$.\\
\pseudokeyword{if} $X_{a_0}=X_{b_0}$: \pseudokeyword{return} $[a_0]$\\
$\mathcal V\gets\{a_0,b_0\}$,\quad $L_0\gets\{i\in[n]:X_{a_0}<X_i<X_{b_0}\}$,\quad $\mathcal A\gets\varnothing$\\
\pseudokeyword{if} $L_0\ne\varnothing$: add $(a_0,b_0,L_0)$ to $\mathcal A$\\
\pseudokeyword{while} $\mathcal A\ne\varnothing$:\\
\>$\mathcal N\gets\varnothing$\\
\>\pseudokeyword{for each} $(a,b,L)\in\mathcal A$:\\
\>\>Sample $v$ uniformly from $L$, and set $P\gets L\cup\{a,b\}$.\\
\>\>$X_z\gets\min\{X_i:i\in P,\ X_i>X_v\}$,\quad $c\gets(X_v+X_z)/2$\\
\>\>$(u,w)\gets\mathsf{Bridge}(P,c)$, and add $u,w$ to $\mathcal V$.\\
\>\>$L^-\gets\{i\in L:X_a<X_i<X_u\}$,\quad $L^+\gets\{i\in L:X_w<X_i<X_b\}$\\
\>\>Add $(a,u,L^-)$ and $(w,b,L^+)$ to $\mathcal N$ if their lists are nonempty.\\
\>$\mathcal A\gets\mathcal N$\\
\pseudokeyword{return} $\mathcal V$ in increasing order of $X$
\end{tabbing}
\end{pseudocode}
\end{algorithm}

For completeness, we analyze the explicit-list Algorithms~\ref{alg:hull-classical} and~\ref{alg:bridge-classical} with unit-cost arithmetic and comparisons. We first bound the cost of one bridge computation. With $d$ retained candidates, a slope test or a pruning pass costs $O(d)$ by scanning the list of retained candidates. Within a round, the expected number of eligible candidates after $t$ tests is at most $d(3/4)^t$, by the rank analysis of Section~\ref{app:bridge-caps}. The probability that another test is needed is at most $\min\{1,d(3/4)^t\}$, so the expected cost of a round, including the final pass, is $O(d\log d)$. For a bridge with $g$ initial candidates, the expected number of retained candidates after $r$ rounds is at most $g\,2^{-r}$, counting a completed computation as empty. Charging $O(\log g)$ per retained candidate and round and summing over $r$ yields $O(g\log g)$ expected time per bridge.

Next we sum over the levels. At level $\ell$ of one chain, let $d_j$ be the size of the interior list of active interval $j$, and let $M_\ell=\sum_jd_j$. The bridge of interval $j$ has $d_j+2=O(d_j)$ candidates, since $d_j\ge1$, so the conditional expected time of the level, including the partitioning, is $O(M_\ell\log n)$. By the proof of Lemma~\ref{lem:depth}, $\mathbb E[\sum_jd_j^2]=\sum_i\mathbb E[Z_\ell(i)]\le n^2(3/4)^\ell$. The lists are disjoint and there are at most $h$ of them, so the Cauchy--Schwarz inequality and the concavity of the square root yield
\[
 \mathbb E[M_\ell]\le \min\{n,\,n\sqrt h\,(3/4)^{\ell/2}\}.
\]
Summing over the levels yields $O(n\log h)$ candidates in total, since each of the first $O(\log h)$ levels contributes at most $n$ candidates and the remaining levels form a geometric series. Every bridge computation finds a different edge of its chain, so ordering and deduplicating the reported vertices takes $O(h\log h)$ time. Including the $O(n)$ initialization, both chains take $O(n\log n\log h)$ expected time.

\section{Writing out a sorted copy}\label{app:materialize}
This appendix justifies the claim of Section~\ref{sec:intro} that sorting the input first does not help.

\begin{lemma}[Materializing the input requires linear queries]
\label{lem:materialization-lower-bound}
Suppose a quantum algorithm, given coordinate-oracle access to
$n$ planar points, explicitly outputs all their coordinates
in sorted order with probability at least $2/3$ on every input.
Then its worst-case query complexity is $\Omega(n)$.
This holds even when the input is already sorted by its first
coordinate.
\end{lemma}

\begin{proof}
Let $b_1,\ldots,b_n$ be arbitrary unknown bits, accessible through
the bit oracle
\[
 O_b\ket{i}\ket{z}=\ket{i}\ket{z\oplus b_i}.
\]
Encode them as the points
\[
 p_i=(i,b_i),\qquad i\in[n].
\]
These points are already sorted by their first coordinate.

A coordinate-value query for this input can be simulated
using one bit-oracle query and additional gates: the first
coordinate is the known address $i$, and the second is $b_i$.
For the reversible exclusive-or convention, the simulation is
\[
 \ket{i}\ket{x}\ket{y}
 \longmapsto
 \ket{i}\ket{x\oplus\operatorname{enc}(i)}
          \ket{y\oplus b_i}.
\]
It works coherently on superpositions of addresses.

If the algorithm uses $T$ coordinate queries, simulate it
using $O(T)$ bit queries. Whenever its output is correct,
the explicit coordinate list reveals every $b_i$.
Computing the exclusive-or of the reported second coordinates
therefore gives
\[
 \operatorname{PARITY}(b)=b_1\oplus\cdots\oplus b_n
\]
with probability at least $2/3$, without further oracle queries.
The bounded-error quantum query complexity of parity is
$\Omega(n)$~\cite{BBCMW01}. Hence $T=\Omega(n)$.
\end{proof}

\begin{remark}
Lemma~\ref{lem:materialization-lower-bound} concerns explicitly
outputting the coordinates, rather than merely returning their
order. On the input family used in the proof, the sorting
permutation is always the identity and requires no queries.
Thus this reduction does not establish a lower bound for
outputting only a sorting permutation.
\end{remark}

\section{Query lower bounds}\label{app:query-lower-bounds}
This appendix shows that the factor $\sqrt{nh}$ in Theorems~\ref{thm:main} and~\ref{thm:hull} cannot be improved, even for sorted input. Fukuzawa, Goodrich, and Irani~\cite[Appendix~D of the full version]{FGI25} exhibited this dependence for convex hulls of sorted input. We give simple reductions from counting for both problems, based on the following bound of Nayak and Wu~\cite[Corollary~1.2]{NW99}: for $1\le w\le N/2$, distinguishing bit strings $b_1,\ldots,b_N$ of Hamming weight $w$ from those of weight $w+1$ with bounded error requires $\Omega(\sqrt{Nw})$ queries to the bits.

\begin{theorem}[Lower bounds]\label{thm:lower}
Let $\mathcal B$ be a quantum algorithm that, for every input of $n$ points with output size $h$, outputs the maxima set with probability at least $2/3$ within $q(n,h)$ input queries, where $q$ is nondecreasing in $h$. Then $q(n,h)=\Omega(\sqrt{nh})$ for $3\le h\le n/2$. The same holds for the convex hull problem for $6\le h\le n/2$. Both bounds hold for lexicographically sorted input.
\end{theorem}

\begin{figure}[!htb]
\centering
\begin{tikzpicture}[font=\small]
\begin{scope}[x=.52cm,y=.4cm]
\draw[->,black!60] (-.3,0)--(8.1,0) node[right] {$x$};
\draw[->,black!60] (0,-1.7)--(0,7) node[above] {$y$};
\draw[densely dotted,black!45] (1,6)--(6,1);
\foreach \i/\bit in {1/1,2/0,3/1,4/1,5/0,6/1}{
  \ifnum\bit=1 \fill[blue!65!black] (\i,7-\i) circle (2.3pt);
  \else \fill[black!45] (\i,-1) circle (2.3pt); \fi}
\fill[orange!80!black] (7,0) circle (2.5pt) node[above] {$(N{+}1,0)$};
\node at (3.9,-3) {(a) Maxima, $b=101101$};
\end{scope}
\begin{scope}[xshift=6.6cm,yshift=2.5cm,x=.62cm,y=.3cm]
\draw[->,black!60] (-.3,0)--(6.9,0) node[right] {$x$};
\draw[->,black!60] (0,-11.6)--(0,1) node[above] {$y$};
\draw[black!35,domain=0:6,samples=40] plot (\x,{-\x*\x/4});
\draw[blue!65!black,thick] (0,0)--(1,-.25)--(3,-2.25)--(4,-4)--(6,-9)--(6,-11)--(0,-11)--cycle;
\foreach \i/\bit in {1/1,2/0,3/1,4/1,5/0}{
  \ifnum\bit=1 \fill[blue!65!black] (\i,{-\i*\i/4}) circle (2.3pt);
  \else \fill[black!45] (\i,-10.4) circle (2.3pt); \fi}
\foreach \p in {(0,0),(6,-9),(0,-11),(6,-11)}
  \fill[orange!80!black] \p circle (2.5pt);
\node at (3.2,-12.4) {(b) Convex hull, $b=10110$};
\end{scope}
\end{tikzpicture}
\caption{The lower-bound instances of Theorem~\ref{thm:lower}. Blue points encode set bits, gray points encode zero bits, and orange points are fixed. (a) The maxima are the blue points on the antidiagonal and the fixed point. (b) The hull vertices are the blue points on the parabola $y=-x^2$ and the four corners; the vertical axis is not to scale.}
\label{fig:lower}
\end{figure}
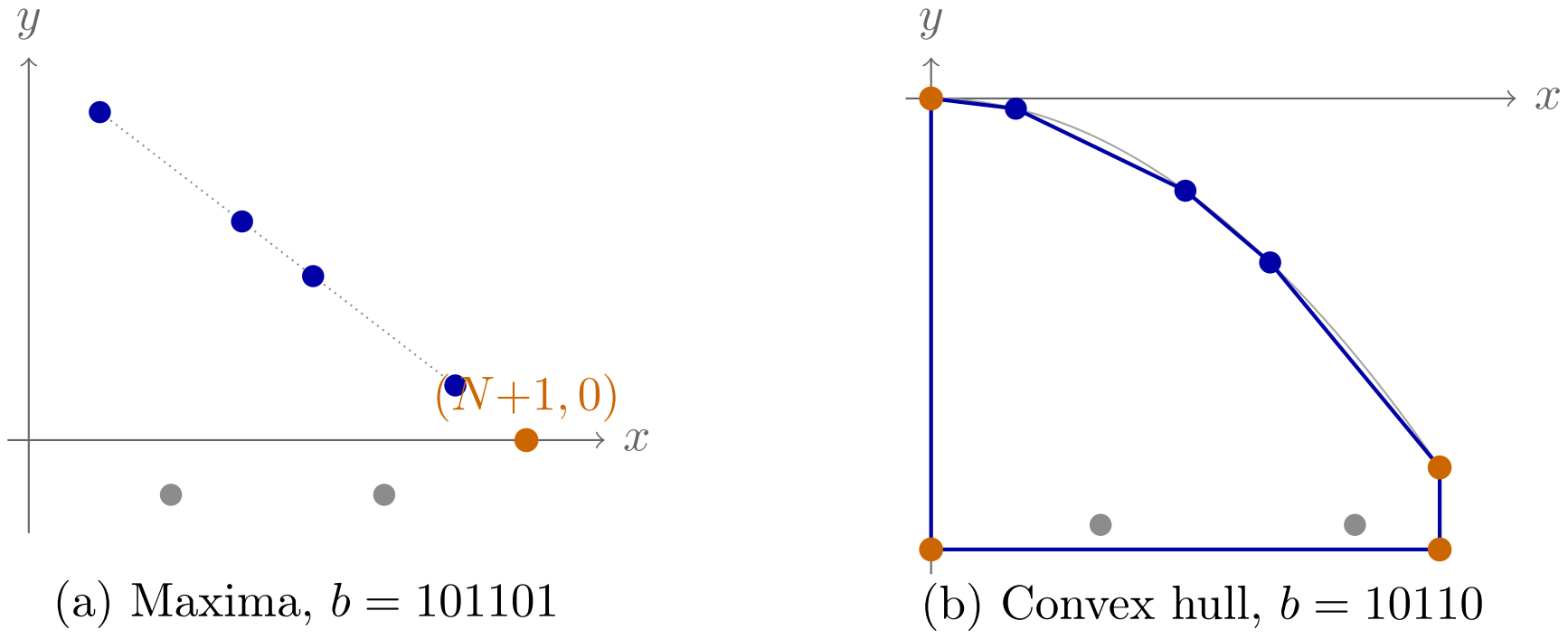

\begin{proof}
\added{The proof uses no lower bound for sorting; its only ingredient is the counting bound of Nayak and Wu stated above.} From bits $b_1,\ldots,b_N$ of weight $w$ or $w+1$ we construct lexicographically sorted point sequences in which each point depends on at most one bit, so that a query to $U_S$ can be simulated with one bit query, and in which the output size determines the weight (Figure~\ref{fig:lower}).

For maxima, we place the point $(i,N+1-i)$ at index $i\in[N]$ if $b_i=1$ and the point $(i,-1)$ otherwise, and we append the fixed point $(N+1,0)$. The fixed point dominates every point with $b_i=0$, the points with $b_i=1$ are pairwise incomparable and are not dominated by the fixed point, and the fixed point is maximal. Hence $h=1+\sum_ib_i$. For hulls, let $M_0=2(N+1)^2+1$, and include the four fixed corners $(0,0)$, $(N+1,-(N+1)^2)$, $(0,-M_0)$, and $(N+1,-M_0)$. For $i\in[N]$ we use the point $(i,-i^2)$ if $b_i=1$ and the point $(i,-M_0+1)$ otherwise. The latter points lie strictly inside the quadrilateral of the corners. Each point with $b_i=1$ is a hull vertex, since the tangent to the parabola $y=-x^2$ at this point lies strictly above all other points, and the corners remain vertices. Hence $h=4+\sum_ib_i$.

In both constructions $n=N+O(1)$, and the output size is $h_0$ or $h_0+1$ for some $h_0=\Theta(w)$. We run $\mathcal B$ for at most $q(n,h_0+1)$ queries and output the weight implied by the size of its output. Since $q$ is nondecreasing in $h$, this procedure distinguishes the two weights with probability at least $2/3$, and therefore $q(n,h_0+1)=\Omega(\sqrt{Nw})$. Choosing $N=n-1$ and $w=h-2$ for maxima, and $N=n-4$ and $w=h-5$ for hulls, yields $h_0+1=h$, $w\le N/2$, and $\sqrt{Nw}=\Omega(\sqrt{nh})$ in the stated ranges.
\end{proof}

\section{Further applications}\label{app:applications}
This appendix derives the three corollaries of the hull algorithm mentioned in Section~\ref{sec:intro}\added{ and then, in Section~\ref{app:unit-envelope}, an application that uses neither the hull nor the maxima algorithm}. In each \added{of the three hull-based} \deleted{case}\added{cases} the input is in arbitrary order, we assume coherent access to exact rational input records, and the algorithm returns the output with probability at least $1-\delta$ within $O(\sqrt{nh}\log^4(n/\delta))$ input queries, where $h$ is the output parameter defined below.

\subsection{Upper envelopes of lines}
Let $\ell_i(x)=a_ix+b_i$, for $i\in[n]$, be lines with distinct slopes, and let $h$ be the number of pieces of positive length of their upper envelope. The support function of the convex hull of the coefficient points $(a_i,b_i)$ in direction $(x,1)$ equals $\max_i\ell_i(x)$. Hence the lines that contribute to the envelope correspond to the vertices of the upper convex chain of the coefficient points. We run the upper-chain algorithm in the original coefficient coordinates; distinct slopes yield distinct horizontal coordinates, so the rotation can be omitted. One query to the coefficients of a line supplies the corresponding point. For consecutive reported lines $i$ and $j$ in slope order, the breakpoint is $(b_i-b_j)/(a_j-a_i)$, and the breakpoints together with the coefficients describe the entire envelope.

For comparison, Sadakane, Sugawara, and Tokuyama~\cite[Theorem~3.1]{SST02} find the lowest point of an upper envelope with $O(\sqrt n\log^2n)$ geometric operations. For reporting the entire envelope, a quantum Jarvis march on the upper chain yields an $\Ot(h\sqrt n)$ bound, and the upper-chain algorithm of Fukuzawa, Goodrich, and Irani yields $\Ot(\sqrt{nh})$ if the input is sorted by slope~\cite[Section~4 and Lemma~6]{FGI25}.

\subsection{Bounded half-plane intersection}
Let $K=\bigcap_{i=1}^n\{x\in\mathbb R^2:a_i\cdot x\le b_i\}$ be bounded with $h$ edges, and suppose that we are given a rational point $q$ that satisfies every inequality strictly. Let $d_i=a_i/(b_i-a_i\cdot q)$. Substituting $x=q+z$ yields $K-q=\{z:d_i\cdot z\le1\text{ for all }i\}$, which is the polar of $D=\operatorname{conv}\{d_i:i\in[n]\}$. Since $K$ is bounded, the origin lies in the interior of $D$, and the vertices of $D$ correspond to the $h$ distinct edges of $K$. We compute each $d_i$ reversibly from the record of constraint $i$ and apply the hull algorithm to the resulting implicit points. The cyclically ordered edge-defining constraints then yield the vertices of $K$ by intersecting consecutive boundary lines. For comparison, Sadakane, Sugawara, and Tokuyama~\cite[Corollary~4.3]{SST02} obtain $O(h\sqrt n\log n)$ geometric operations for this problem, phrased as the construction of the cell of an arrangement that contains $q$.

\subsection{Farthest-point Voronoi diagrams}
Let $h$ be the number of hull vertices of $n$ distinct sites in the plane, no three of which are collinear and no four cocircular. If a site $p$ that is not a hull vertex is written as a convex combination of hull vertices, the strict convexity of the squared distance to a fixed location $x$ yields $\|x-p\|^2<\max_v\|x-v\|^2$, where the maximum ranges over the hull vertices. Hence only hull vertices have nonempty farthest-point cells. We retrieve the coordinates of the reported vertices and construct the diagram from their cyclic order with $O(h)$ geometric operations~\cite[Section~4]{AGSS89}. Combining this postprocessing with the quantum hull algorithm of Sadakane, Sugawara, and Tokuyama~\cite[Theorem~4.4]{SST02} yields an $\Ot(h\sqrt n)$ bound in geometric operations.

In all three \added{hull-based} applications we allow $O(h)$ additional queries to retrieve the output records, which is within the query bound because $h\le n$. The classical construction of the output uses $O(h)$ geometric operations. The additional gate and classical bit-operation bounds are $\Ot(C\sqrt{nh})$, where $C$ bounds the record widths and the local processing costs, including the exact arithmetic for normalization, line intersections, and the Voronoi construction. For half-plane intersection, $C$ also accounts for the encoding length of the supplied point $q$.

\begin{addedblock}
\subsection{Upper envelopes of unit segments}\label{app:unit-envelope}
We finally give an application that uses neither the hull nor the maxima algorithm. Let $s_j=[l_j,l_j+1]\times\{y_j\}$, for $j\in[n]$, be horizontal segments of unit length with rational coordinates, given in arbitrary order. We write $j\succ i$ if $(y_j,-j)>(y_i,-i)$, and for $x\in\mathbb R$ we let $\tau(x)$ be the $\succ$-maximal segment whose projection $[l_j,l_j+1]$ contains $x$, or $\bot$ if there is none. The function $\tau$ is piecewise constant and changes only at \emph{event positions}, the values $l_j$ and $l_j+1$. For an event position $c$, the segments on top immediately to the right and to the left of $c$ are
\[
 \tau(c^+)=\max\nolimits_\succ\{j:c-1<l_j\le c\}\qquad\text{and}\qquad
 \tau(c^-)=\max\nolimits_\succ\{j:c-1\le l_j<c\},
\]
with $\max_\succ\varnothing=\bot$, and $c$ is a \emph{breakpoint} if $\tau(c^-)\ne\tau(c^+)$. The upper envelope is described by its $h$ breakpoints in increasing order, each with $\tau(c^+)$. A segment $j$ appears on the envelope if and only if the largest $l_i\le l_j$ and the smallest $l_i\ge l_j$ over all $i\succ j$, with $\mp\infty$ if there is none, differ by more than one. Appearance thus depends on the distance between the nearest higher segments rather than on dominance or convex position, and it cannot be evaluated from the record of $j$ alone. Repeatedly finding the next breakpoint by maximum finding~\cite{DH96} yields $\Ot(h\sqrt n)$ queries.

\begin{corollary}[Upper envelope of unit segments]\label{cor:unit-envelope}
Let $0<\delta<1/2$. Given $U_S$ for $n$ horizontal unit segments in arbitrary order, a quantum algorithm outputs the breakpoints of their upper envelope in increasing order, each with the segment on top immediately to its right, with probability at least $1-\delta$ and uses
\[
 Q=O(\sqrt{nh}\log^2(n/\delta)),\qquad G,W=\Ot(C\sqrt{nh}),\qquad S_{\rm aux}=\Ot(Ch),
\]
where the local cost $C\ge\log n$ bounds the bit length of a segment record with its index and the cost of comparing the values $l_j$, $l_j\pm1$, and $y_j$.
\end{corollary}

\begin{proof}
The classical algorithm maintains disjoint open \emph{active} intervals $J=(a,b)$ of abscissae, whose endpoints are event positions or $\pm\infty$, each with the segment $s_J=\tau(a^+)$, where $s_J=\bot$ if $a=-\infty$. Every active interval contains a breakpoint, and every unreported breakpoint lies in an active interval; initially, the only active interval is $(-\infty,+\infty)$.

\emph{Test.} Let $\mu_J$ be the $\succ$-maximal segment with $l_j\in J$, or $\bot$. We claim that $J$ contains a breakpoint if and only if $\mu_J\ne\bot$ in the case $s_J=\bot$, and $l_{s_J}+1<b$ or $\mu_J\succ s_J$ otherwise. A segment with $l_j\le a$ whose projection meets $J$ contains $a$ and a point to its right, and hence is not above $s_J$. If the condition fails, $s_J$ covers $J$, or $s_J=\bot$ and no segment meets $J$, and no segment starting in $J$ is above $s_J$; thus $\tau=s_J$ on $J$. Conversely, $\tau=s_J$ immediately to the right of $a$, and $J$ contains a breakpoint if $\tau$ takes another value in $J$. If $s_J\ne\bot$ and $l_{s_J}+1<b$, it does so to the right of $l_{s_J}+1\in J$, where $s_J$ ends. Otherwise $\mu=\mu_J$ is above $s_J$ or $s_J=\bot\ne\mu$; every segment containing points immediately to the right of $l_\mu$ starts in $(a,l_\mu]$ or contains $a$, so $\tau(l_\mu^+)=\mu\ne s_J$.

\emph{Rounds.} Each round uses three batched queries. The first is a batched sampling query over $2n$ \emph{event records}, one for each event position and each loaded with one query, keyed by position; it selects in every active interval $J$ a uniform pivot event at position $c_J$. The second computes $\tau(c_J^\pm)$ for all pivots: the at most $2k$ values $c_J$ and $c_J-1$ split the line into at most $4k+1$ disjoint pieces, namely these values themselves and the open gaps between consecutive ones, and a batched optimization query of $\succ$ with key $l_j$ returns the top segment starting in each piece. Single values are expressed as open key intervals by lexicographic keys $(l_j,0)$, as in Section~\ref{sec:hull-batched}. Each set in the display is a union of consecutive pieces, so a sparse table yields all values $\tau(c_J^\pm)$ with $O(k\log k)$ comparisons. The algorithm reports $c_J$ with $\tau(c_J^+)$ if $c_J$ is a breakpoint. The third query is a batched optimization of $\succ$ with key $l_j$ over the children $J^-=(a,c_J)$, with $s_{J^-}=s_J$, and $J^+=(c_J,b)$, with $s_{J^+}=\tau(c_J^+)$, and the test keeps exactly the children that contain a breakpoint. The children cover $J$ except for the pivot, so the invariant is preserved, every breakpoint is reported once, and a round has $k\le h$ active intervals; its queries have at most $4k+1$ groups.

\emph{Resources.} We order the event records of an active interval by position and record index. The pivot has a uniformly random rank $r$ among the $g$ event records of its interval, and the children contain only events at smaller or larger positions. By Lemma~\ref{lem:depth} with $2n$ candidates, no interval is active after $D=\lceil\ln(8n^2/\delta)/\ln(4/3)\rceil$ rounds, except with probability $\delta/2$. Active intervals contain an event position, so the simulation reports failure if it receives $\bot$ for one in a pivot query. Every batched query is posed on $O(n)$ records, and $h\le2n$. We apply Lemma~\ref{lem:transfer} with $L=3D$, $k_{\max}=4h+1$, $\Phi=O(D\sqrt{nh})$, $Q_0=O(Dh)$ for reading the answers, and $W_0=O(CDh\log n)$, and since $D=O(\log(n/\delta))$, this yields the stated bounds.
\end{proof}

The query bound is optimal up to polylogarithmic factors. For bits $b_1,\ldots,b_N$, take the segment with $l=0$ and $y=N+1$, the segment with $l=3/4$ and $y=0$, and for $i\in[N]$ the segment with $l=i/(2N)$ and $y=N+1-i$ if $b_i=1$ and $y=-1$ otherwise. The first segment is on top on $[0,1]$. To the right of $1$, the segments with $b_i=1$ appear in increasing order of $i$, each until it ends, then the segment at height $0$ until $7/4$; the segments with $b_i=0$ never appear. Hence the envelope has $h=3+\sum_ib_i$ breakpoints if some $b_i=1$, and each segment depends on at most one bit. The argument in the proof of Theorem~\ref{thm:lower}, with $N=n-2$ and $w=h-4$, shows that $\Omega(\sqrt{nh})$ queries are necessary for $5\le h\le n/2$.
\end{addedblock}

\end{document}